\documentclass{cernrep} 
\usepackage[T1]{fontenc}
\usepackage[bookmarks, colorlinks=true, linktoc=page, pdftex, linkcolor=black, citecolor=black, urlcolor=blue]{hyperref}
\usepackage{fancyhdr}
\fancyhfoffset{4 mm}
\fancypagestyle{ARTICLE}{%
\fancyhf{} % clear all header and footer fields
\lhead{\hfill CERN Accelerator School Proceedings ---
{\it RF for Accelerators} ---  Berlin, Germany,  2023\hfill}
\lfoot{\hspace{3 mm} Available online at \url{https://cas.web.cern.ch/previous-schools}}
\rfoot{\thepage\hspace*{3mm}}

}
\fancypagestyle{ARTTITLE}{%
\fancyhf{}
\lhead{\hfill CERN Accelerator School Proceedings ---
{\it RF for Accelerators} ---  Berlin, Germany,  2023\hfill}
\lfoot{\hspace{3 mm} Available online at \url{https://cas.web.cern.ch/previous-schools}}
\rfoot{\thepage\hspace*{3mm}}

}

\usepackage{varwidth}
\usepackage{xcolor}
\usepackage{subcaption}
\usepackage{caption}
\def\unsty{\ \mathrm}

\begin{document}
\title{RF Feedback}
 
\author {H. Damerau}

\institute{CERN, Geneva, Switzerland}

\begin{abstract}

Feedback systems are commonly applied to stabilize charged particle beams in accelerators. In the longitudinal plane, the beam induced voltage in a radio-frequency (RF) system can drive the beam unstable.  Local feedback then decreases the beam-coupling impedance of the cavity. When the origin of a~beam instability causing beam quality degradation and loss of particles has not been identified or cannot be removed,  global feedback is applied to mitigate it. A~general stability criterion for bandwidth-limited RF feedback is derived. It shows that the maximum feedback gain is limited by the loop delay. It will be explained that this gain limitation can be overcome with a 1-turn delay or narrow-band multi-harmonic feedback by taking advantage of the periodic passage of bunches through an RF system in a circular accelerator. For a multi-bunch beam in a synchrotron, global feedback systems can either stabilize the~beam bunch-by-bunch in the time domain, or mode-by-mode in the frequency domain. Examples for RF feedback implementations are compared, and criteria to choose the appropriate architecture for a given application are established. 

\end{abstract}


\maketitle % this produces the title block
 \thispagestyle{ARTTITLE}
\section{Introduction}

\begin{figure}[htb]
	\centering
	\includegraphics[width=0.6\linewidth]{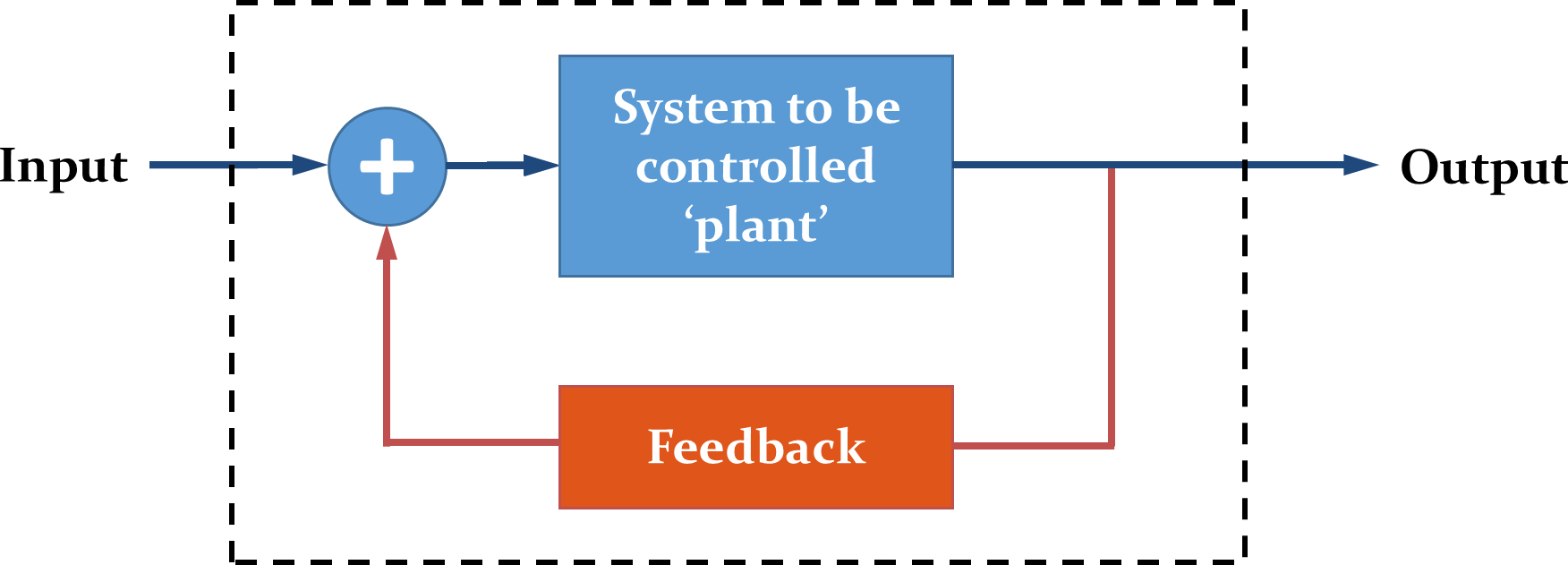}
	\caption{Simple feedback model. The system to be controlled is called plant. Its properties can be changed by feeding a processed fraction of the output back into the input.}
	\label{fig:FeedbackModel}
\end{figure}

Feedback is a powerful technique to correct imperfections of a system or to make it more robust against external perturbations. A fraction of the output of the system to be improved is injected back into its input~(Fig.~\ref{fig:FeedbackModel}).
In the longitudinal plane feedback is mainly applied to reduce the beam induced voltage in accelerating cavities, as well as to mitigate longitudinal beam instabilities.

Without RF feedback an accelerating cavity is a reciprocal system, and voltage at the gap can be induced by the beam as easily as it can be generated by the RF amplifier driving the cavity. With feedback the current from the power amplifier is modified such that the beam induced voltage is partially compensated. One or multiple local feedback loops therefore aim at reducing this beam induced voltage by decreasing the apparent impedance of the cavity. At the same time, the impedance experienced by the~RF amplifier should ideally remain unchanged to not compromise the power efficiency of the accelerating system.

Direct wideband feedback is commonly applied as a first layer of beam induced voltage reduction. A fraction of the gap voltage containing the contribution from RF amplifier and beam is compared to the forward signal from the low-level RF system, independent of beam induced voltage, at its input and re-injected with the appropriate phase into the amplifier chain. The power of the RF amplifier is hence used to counteract the beam induced voltage. Due to the inherently large bandwidth, mostly defined by the bandwidth of the cavity resonator, the direct feedback has a stringent gain limitation. To overcome it, narrow-band feedback is employed to reduce the cavity impedance around the revolution frequency harmonics. This can be in the form of a feedback system with regularly spaced pass-bands, referred to as 1-turn delay feedback, at the revolution frequency side-bands of the RF frequency. Alternatively, filter banks, treating each revolution frequency harmonic individually, can provide more flexibility. This so-called multi-harmonic feedback has become more wide-spread with the advent of digital signal processing.

Longitudinal beam instabilities with not exactly known driving impedance or
of unknown mechanism are mitigated by global feedback systems. They detect the signature of the instability either in the~time or in the frequency domain. In the most simple case, this can be a modulation of the bunch arrival time or the presence of a specific frequency component in the spectrum of the beam, respectively.

Starting from a review of the parameters describing the resonant mode of an accelerating cavity coupled to an amplifier, the transfer function and limitations of the direct feedback are introduced. The~formalism is then extended to 1-turn delay and multi-harmonic feedback. Finally, the signal processing for global feedback operating either bunch-by-bunch in the time domain, or mode-by-mode in the~frequency domain is discussed.

\section{RF system model}

A prerequisite for the discussion of the effect of a local feedback to reduce
the beam induced voltage is the modeling of the RF system as a simplified
lumped element circuit, starting from the fundamental mode of the RF
cavity.

\subsection{Cavity parameters}

\begin{figure}[htb]
	\centering
	\includegraphics[width=0.28\linewidth]{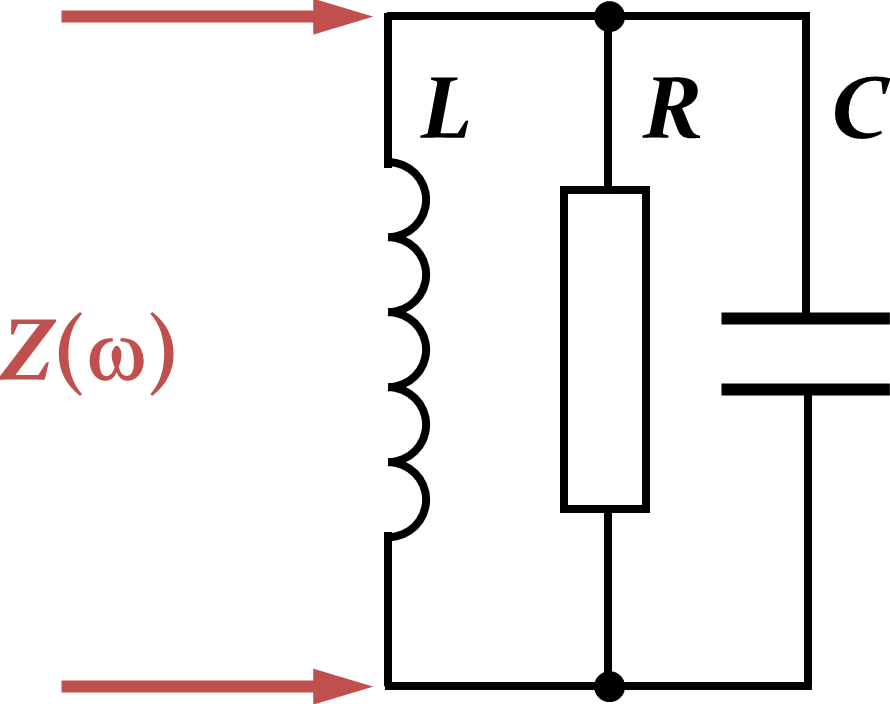} \hspace*{3em}
	\includegraphics[width=0.34\linewidth]{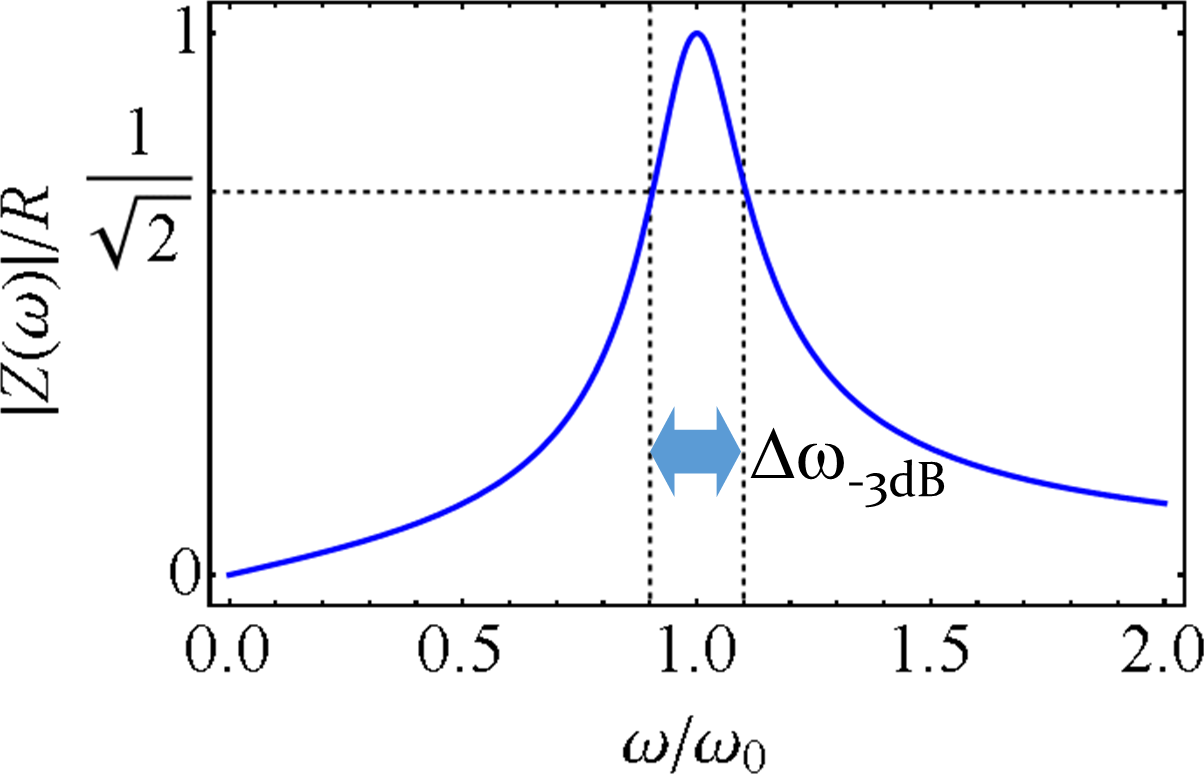}
	\caption{Lumped element representation of one resonance of one resonant mode of an RF cavity~(left) and the~resulting impedance curve in the frequency domain~(right).}
	\label{fig:CavitySketchesWithChargePassingThrough}
\end{figure}

The resonance of each mode of an RF cavity can be represented as a lumped element circuit according to Fig.~\ref{fig:CavitySketchesWithChargePassingThrough}~(left).
The parallel arrangement has been chosen as the large shunt impedance at the fundamental resonance is a main design parameter of accelerating cavities in particle accelerators. The admittance of the parallel circuit of resistance, $R$, inductance, $L$, and capacitance, $C$, can be written as
\begin{equation}
    \frac{1}{Z(\omega)} = \frac{1}{R} + \frac{1}{i \omega L} + i \omega C \, .
    \label{eqn:lumpedElementResonanceImpedance}
\end{equation}
%The energy in the circuit oscillates between the inductance and the capacitor, while the resistor represents the losses.
Figure~\ref{fig:CavitySketchesWithChargePassingThrough}~(right) shows the normalized resonance curve. At the resonance frequency
\begin{equation*}
    \omega_0 = \frac{1}{\sqrt{LC}}
\end{equation*}
the reactive impedances of inductance and capacitor compensate each other such that the net impedance $Z(\omega)$ in Eq.~(\ref{eqn:lumpedElementResonanceImpedance}) becomes purely resistive, $Z(\omega_0) = R$. For RF systems in particle accelerators, the three elements $R$, $L$ and $C$ are not practical and the form
\begin{equation}
    Z(\omega) = \frac{R}{1+iQ \left(\cfrac{\omega^2 - \omega_0^2}{\omega \omega_0} \right)} \simeq  \frac{R}{1 + 2iQ \frac{\Delta \omega}{\omega_0}}
    \label{eqn:resonanceImpedanceInResonanceFrequencyAndGeometryFactor}
\end{equation}
is a more convenient form of Eq.~(\ref{eqn:lumpedElementResonanceImpedance}). The quality factor, $Q$, is generally defined as $2\pi$ times the ratio of stored energy in an oscillating system and the energy lost during one oscillation period: 
\begin{equation*}
    Q = 2 \pi \frac{\text{Stored energy}}{\text{Energy lost per oscillation period}} = \omega_0 \frac{\text{Stored energy}}{\text{Average power loss}} = \frac{\omega_0 E}{P} \, .
\end{equation*}
For the lumped element circuit Fig.~\ref{fig:CavitySketchesWithChargePassingThrough}~(left) the energy of the resonant circuit is stored in the inductance and the capacitor. It is continuously transferred between these two elements. The energy loss of the circuit is determined by the
resistor, $R$. The quality factor can be written as
\begin{equation}
    Q = \omega_0 RC = \frac{R}{\omega_0 L} \, .
    \label{eqn:cavityQualityFactorRelations}
\end{equation}

\subsection{RF power amplifier and beam}

\begin{figure}[htb]
	\centering\includegraphics[width=.6\linewidth]{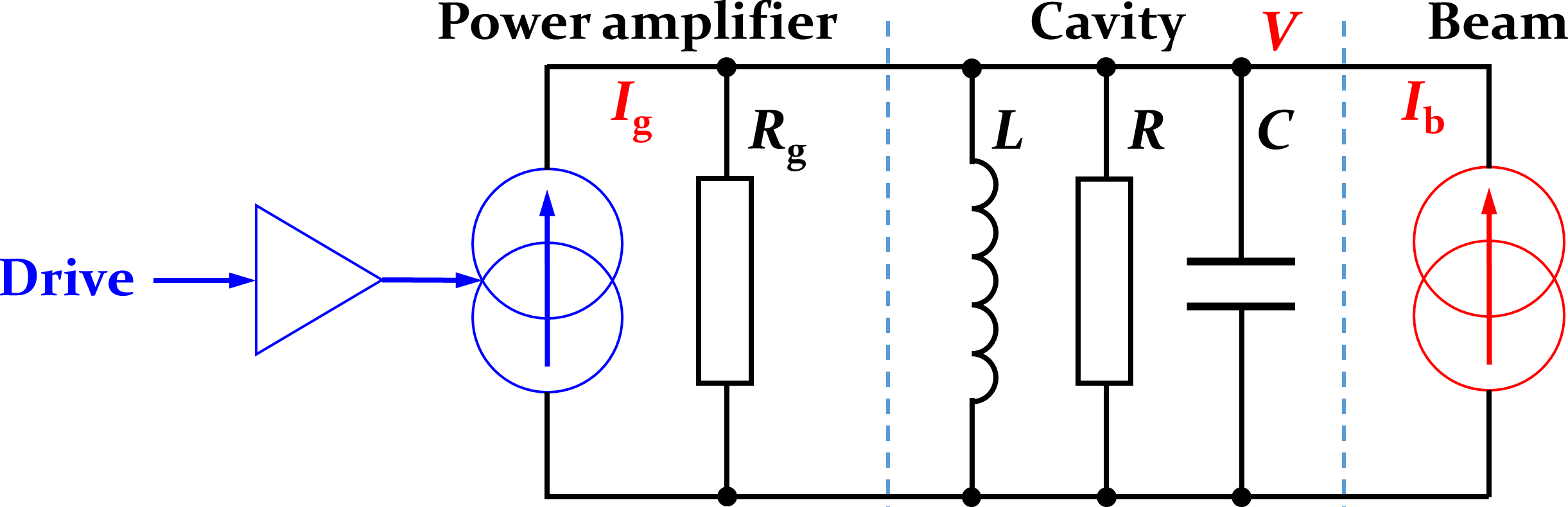}
	\caption{Lumped element circuit of the fundamental mode of an accelerating cavity driven by an RF power amplifier, represented as a current source and the generator impedance, $R_\mathrm{g}$. The beam also contributes to the cavity gap voltage as a current source.}
	\label{fig:LumpedElementCircuitModelWithBeamAndAmplifier}
\end{figure}

A simplified set-up extending the circuit in Fig.~\ref{fig:CavitySketchesWithChargePassingThrough} to an RF system in a particle accelerator is sketched in Fig.~\ref{fig:LumpedElementCircuitModelWithBeamAndAmplifier}~\cite{boussard1991}.
To generate the intended voltage, $V$, at the cavity gap, the resonator is driven by a power amplifier, represented as a voltage controlled current source. The source impedance of the amplifier is modeled as the generator impedance, $R_\mathrm{g}$. It is important to note that this impedance is non-dissipative since the amplifier does not consume any power in the output resistor.

The RF cavity itself is a reciprocal system and the beam, represented as a current source in Fig.~\ref{fig:LumpedElementCircuitModelWithBeamAndAmplifier}, can induce voltage as well as the power amplifier. While the energy transfer from the RF power amplifier to the beam is the wanted direction of power flow to accelerate particles, measures must be taken to reduce the voltage induced by the beam. Obviously, a reduction of the cavity shunt impedance, $R$, decreases the beam induced voltage. However, this technique is extremely inefficient as the RF power with a parallel shunt resistance, $R_\mathrm{shunt}$, would increase proportional to ($R+R_\mathrm{shunt})/R_\mathrm{shunt}$. Feedback systems in RF systems for particle accelerators are a much more elegant and efficient path to reducing the beam induced voltage.

\section{Direct RF feedback}

\begin{figure}[htb]
	\centering\includegraphics[width=.6\linewidth]{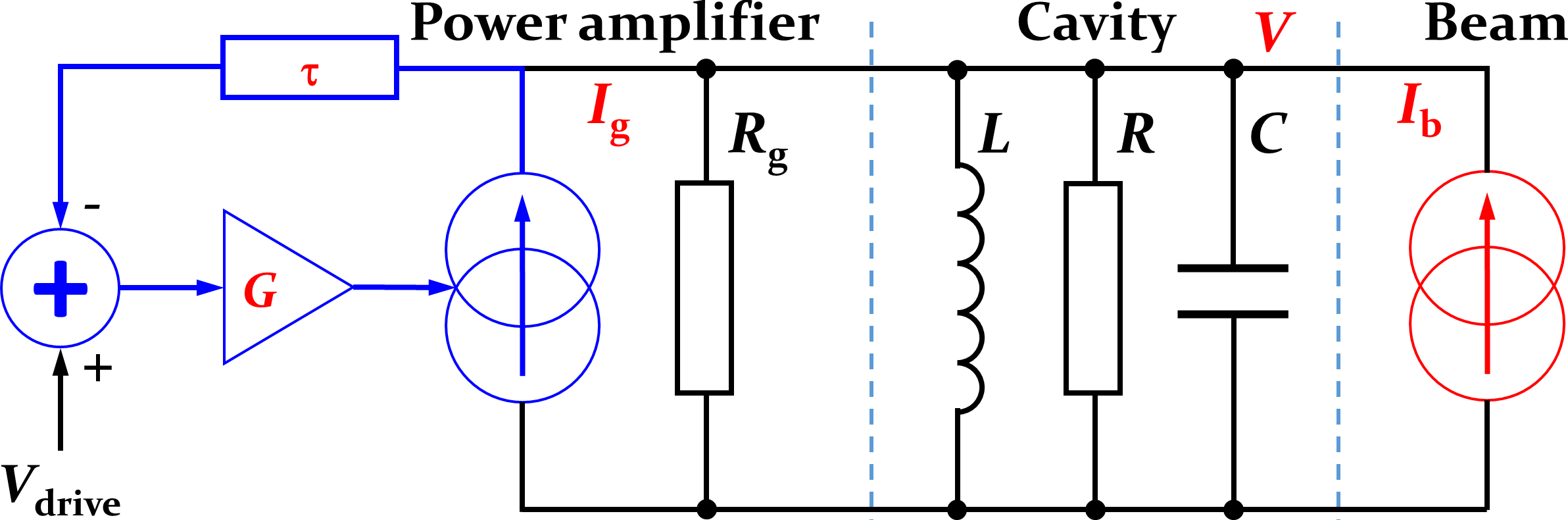}
	\caption{Lumped element circuit of the fundamental mode of an accelerating cavity driven by an RF power amplifier, represented by current source and generator impedance, $R_\mathrm{g}$. Direct feedback is applied to act against the beam induced voltage by feeding a fraction of the gap voltage back into the input of the power amplifier.}
	\label{fig:LumpedElementCircuitModelWithBeamAndAmplifierAndDirectRFFeedback}
\end{figure}

The voltage induced by the beam current can be reduced by employing the
RF power amplifier to generate an opposing current. Such a compensation current can be derived by picking up the gap voltage, which contains contributions from RF amplifier and beam, subtracting the RF drive signal and re-injecting the~difference signal through the amplifier back to the cavity gap. Figure~\ref{fig:LumpedElementCircuitModelWithBeamAndAmplifierAndDirectRFFeedback} illustrates the most simple set-up of a direct RF feedback around the RF power amplifier~\cite{boussard1985,pedersen1985,rees1989,garoby1989,pedersen1992,garoby1996,baudrenghien2000a,dey2001}.
The feedback can be parametrized by the open loop gain, $G$, in units of current per voltage and its total loop delay, $\tau$. The latter is caused by unavoidable signal path delay due to the physical size of cavity and amplifier, as well as by the latency of the amplifier chain itself. In digital systems also the latency of the conversion from analog and back must be added, together with the one of the signal processing.

Any delay introduces a frequency dependent phase shift. Mathematically this can be expressed as a phase rotation
\begin{equation*}
    e^{-i(\omega - \omega_0) \tau} = e^{-i \Delta \omega \tau}
\end{equation*}
applied to the gap voltage of the cavity. The reference frequency arbitrarily defines the frequency at which the dephasing due to the delay vanishes.

The total current in the cavity~(Fig.~\ref{fig:LumpedElementCircuitModelWithBeamAndAmplifierAndDirectRFFeedback}) becomes
\begin{equation}
    I(\omega) = I_\mathrm{b}(\omega) + I_\mathrm{g}(\omega) \, .
    \label{eqn:directFeedbackTotalCurrentInCavity}
\end{equation}
In the simplified scenario without external drive voltage, $V_\mathrm{drive} = 0$, the generator current is derived by propagating the total cavity voltage, $V$, through the feedback path:
\begin{equation}
    I_\mathrm{g}(\omega) = - V(\omega) \, G e^{-i \Delta \omega \tau} \, .
    \label{eqn:directFeedbackCurrentPathContribution}
\end{equation}
The phase between cavity voltage and correction current has been chosen to obtain a 180 deg phase shift between $I_\mathrm{g}$ and $V$ at the reference frequency, $\Delta \omega = \omega - \omega_0 = 0$. Combining Eqs.~(\ref{eqn:directFeedbackTotalCurrentInCavity}) and~(\ref{eqn:directFeedbackCurrentPathContribution}) results in a gap voltage of
\begin{equation}
    V(\omega) = \frac{ I_\mathrm{b}(\omega) Z(\omega) }{ 1 + Z(\omega) \, G e^{-i \Delta \omega \tau} } \, .
    \label{eqn:directFeedbackTotalCavityVoltage}
\end{equation}
The new cavity impedance, $Z_\mathrm{fb}$, relevant to the beam is generally defined as the differential change of the cavity voltage, $dV$, for the beam induced current, $dI_\mathrm{b}$,
\begin{equation}
    Z_\mathrm{fb}(\omega) = \frac{ Z(\omega) }{ 1 + Z(\omega) \, G e^{-i \Delta \omega \tau} } \, ,
    \label{eqn:differentialBeamImpedanceWithDirectRFFeedback}
\end{equation}
obtained by differentiation of Eq.~(\ref{eqn:directFeedbackTotalCavityVoltage}), with the bare cavity impedance according to Eq.~(\ref{eqn:resonanceImpedanceInResonanceFrequencyAndGeometryFactor}). Assuming large feedback gain such that $Z(\omega) \, G e^{-i \Delta \omega \tau} \gg 1$, the RF system impedance with feedback is inversely proportional to its gain, $G$. It is important to point out that the reduction of the shunt impedance of the~cavity for the beam does not reduce it for the amplifier. The same gap voltage will still be generated for a given RF power, with and without feedback. The direct feedback nonetheless reduces the forward voltage gain, $V/V_\mathrm{drive}$. As long as the power level at the summing point~(Fig.~\ref{fig:LumpedElementCircuitModelWithBeamAndAmplifierAndDirectRFFeedback}) does not become too large, this is not an issue. Missing gain on the low-power side upstream of the summing point can be easily compensated by additional amplification in the low-power part.

\subsection{Gain limit of the direct RF feedback}

The frequency dependent phase error in the direct feedback is dominated by the loop delay, $\tau$, as well as by the non-linear dephasing due to the cavity transfer function, $Z(\omega)$. Under the well-justified assumption that the amplifier covers a much larger frequency range than the cavity, the bandwidth of the latter~(Fig.~\ref{fig:CavitySketchesWithChargePassingThrough}) defines the one of the feedback loop. To keep the system stable the feedback gain must decay to below unity when the dephasing approaches $\pi$. Otherwise the system starts to oscillate due to the close-to in-phase signal from the feedback path, causing the system to become unstable.

The maximum stable gain of the direct feedback loop is defined by gain and phase at the bandwidth limits of system. The bare cavity impedance Eq.~(\ref{eqn:resonanceImpedanceInResonanceFrequencyAndGeometryFactor}) to be inserted in Eq.~(\ref{eqn:differentialBeamImpedanceWithDirectRFFeedback}) can thus be further approximated to
\begin{equation*}
    Z(\omega)  \simeq  \frac{R}{2iQ \frac{\Delta \omega}{\omega_0}} \, .
\end{equation*}
The stability limit is evaluated by calculating the phase deviation of the system at which the feedback loop gain becomes unity, 
\begin{equation}
    G|Z(\Delta \omega_\tau)| = G \frac{R}{2Q \frac{\Delta \phi_\tau}{\omega_0 \tau}} \equiv 1 \, .
    \label{eqn:gainAtUnity}
\end{equation}
The phase rotation of $\Delta \phi_\tau = \Delta \omega_\tau \tau$ is caused by the delay. Resolving Eq.~(\ref{eqn:gainAtUnity}) for $\Delta \phi_\tau$ results in 
\begin{equation*}
    \Delta \phi_\tau = G \frac{R}{Q} \frac{\omega_0 \tau}{2} \, .
\end{equation*}
%To evaluate the stability limit, including the phase rotation of $\Delta \phi_\tau = \Delta \omega_\tau \tau$ from the delay, the phase deviation
%\begin{equation*}
%    G|Z(\Delta \omega_\tau)| = G \frac{R}{2Q \frac{\Delta \phi_\tau}{\omega_0 \tau}} \equiv 1
%\end{equation*}
%must then be calculated for the frequency offset at which the feedback gain becomes unity, resulting in
%\begin{equation*}
%    \Delta \phi_\tau = G \frac{R}{Q} \frac{\omega_0 \tau}{2} \, .
%\end{equation*}
This phase offset is needed to calculate the phase margin of the feedback loop. This margin
\begin{equation*}
    \Delta \phi_\mathrm{m} = \underbrace{\pi}_{\substack{\text{Optimal phase} \\ \text{for negative} \\ \text{feedback}}} - \underbrace{\frac{\pi}{2}}_{\substack{\text{Cavity} \\ \text{dephasing}}} - \underbrace{\Delta \phi_\tau}_{\substack{\text{Loop} \\ \text{delay}}} = \frac{\pi}{2} - G \frac{R}{Q} \frac{\omega_0 \tau}{2} 
\end{equation*}
would ideally by $\pi$, but is reduced by the dephasing from the cavity and the contribution of the loop delay. The conventional stability limit is defined as the gain at which a phase margin of $\Delta \phi_\mathrm{m} = \pi/4$ remains to prevent the system from becoming unstable, hence
\begin{equation}
    G_\mathrm{max} = \frac{\pi}{2} \frac{1}{R/Q} \frac{1}{\omega_0 \tau} = \frac{\pi}{2} \frac{1}{R} \frac{1}{\Delta \omega_{-3\,\mathrm{dB}}} \frac{1}{\tau} \, .
    \label{eqn:maximumGainWithDirectRFFeedback}
\end{equation}
It is inversely proportional to the delay, $\tau$, of the feedback loop and via the quality factor, $Q$, also to the~bandwidth of the system.

\begin{figure}[htb]
	\centering
    \includegraphics[width=.6\linewidth]{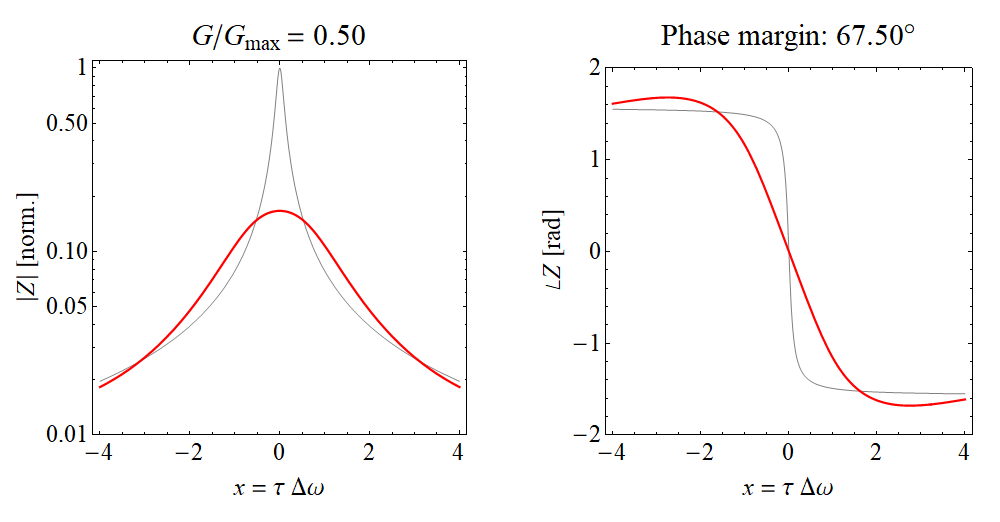}
    \includegraphics[width=.6\linewidth]{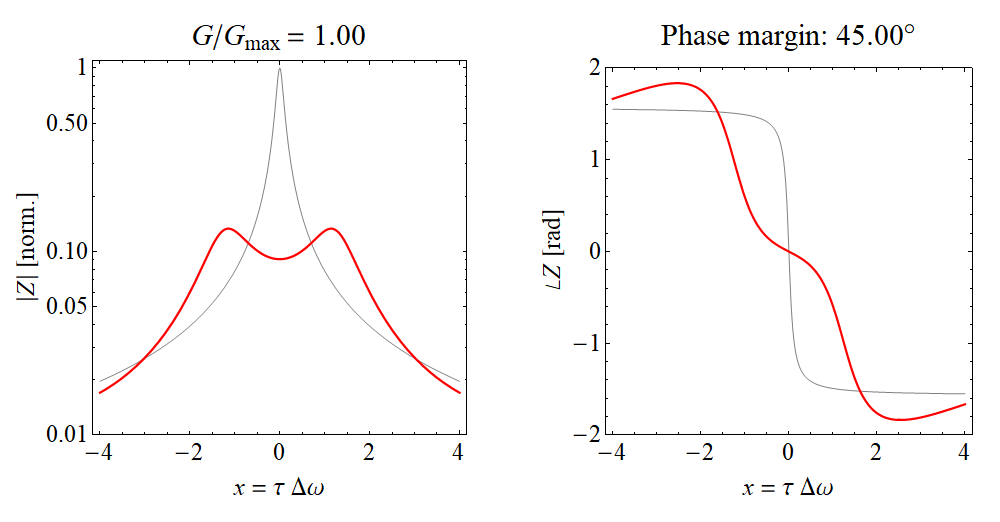}
	\caption{Cavity impedance without (grey) and with (red) feedback in amplitude~(left) and phase~(right) for a normalized gain, $G/G_\mathrm{max}$, of 0.5~(top) and 1~(bottom). }
	\label{fig:NormalizedFeedbackTransferFunctionImpedanceAmplitudePhase}
\end{figure}

\begin{figure}[htb]
	\centering
    \includegraphics[width=.8\linewidth]{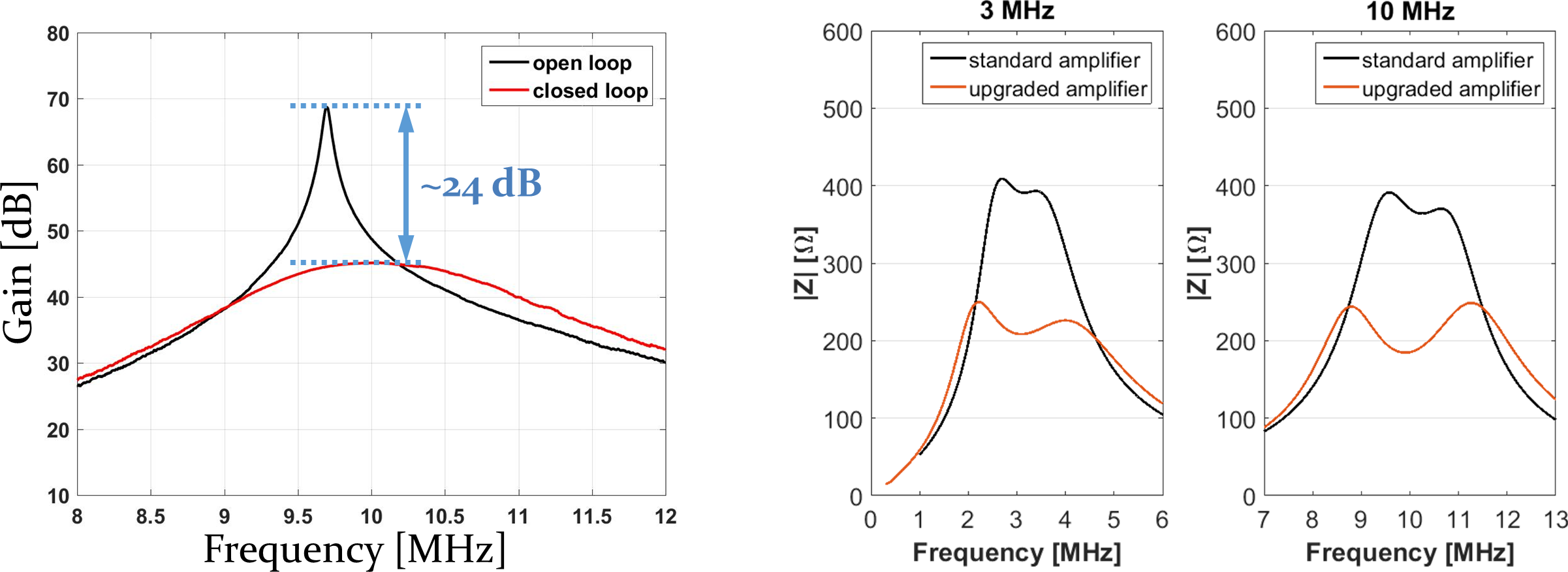}
	\caption{Comparison of open~(left, black) and closed loop (left, red) transfer function of a ferrite-loaded accelerating cavity in the CERN PS, reduced by direct RF feedback. The gain of the feedback has been increased in the~framework of the LHC Injector Upgrade~(LIU) project~\cite{coupard2014}. The cavity can be tuned from about $3\unsty{MHz}$~(middle) to $10\unsty{MHz}$~(right). The impedance before (black) and after (red) the upgrade is plotted. Courtesy of G. Favia.} 
	\label{fig:PS10MHzRFFeedbackMeasurements}
\end{figure}

Combining the expression for the maximum gain with the impedance of the RF cavity reduced by feedback, Eq.~(\ref{eqn:differentialBeamImpedanceWithDirectRFFeedback}) can be translated to normalized units~\cite{baudrenghien2000a}:
\begin{equation*}
    Z_\mathrm{fb}(\omega) = \cfrac{ \cfrac{1}{G} }{ \cfrac{1}{GR} + e^{-i \Delta\omega \tau} + \cfrac{4}{\pi} i \cfrac{G_\mathrm{max}}{G} \Delta \omega \tau} \, .
\end{equation*}
Amplitude and angle of the normalized impedance are plotted in Fig.~\ref{fig:NormalizedFeedbackTransferFunctionImpedanceAmplitudePhase} for a normalized gain, $G/G_\mathrm{max}$, of 0.5~(top) and 1~(bottom).
With increasing gain the resonance curve of the cavity initially becomes wider until an impedance curve with two peaks develops while approaching the maximum gain. When adjusting a real feedback systems this characteristic shape is a clear indicator of the feedback reaching optimum performance.
Figure~\ref{fig:PS10MHzRFFeedbackMeasurements} summarizes transfer function measurements of a main accelerating cavity in the~CERN Proton Synchrotron~(PS), decreased by direct RF feedback.
The original feedback gain of $24\unsty{dB}$ (left) corresponds to a reduction of the shunt impedance and the beam induced voltage by a~factor of almost 16. Following an upgrade of the amplifier chain~Fig.~\ref{fig:PS10MHzRFFeedbackMeasurements}~(middle and right) the impedance is further reduced by a factor of two, and the double-peak structure is clearly visible. For RF cavities with a narrow bandwidth $\Delta \omega_{-3\,\mathrm{dB}}$, feedback gain in excess of $40\unsty{dB}$ is achieved, reducing the beam induced voltage by more than two orders of magnitude~\cite{benedikt2000}. 

Examining the different terms of Eq.~(\ref{eqn:maximumGainWithDirectRFFeedback}), the bandwidth of the feedback is an interesting parameter once the delay has been pushed to the minimum. Until now it was implicitly assumed that only the RF cavity would define the bandwidth of the feedback. However, the bandwidth can also be lowered by an~additional filter in the feedback loop. This technique of course only reduces the cavity impedance within the bandwidth of that filter.

\section{1-turn delay and multi-harmonic feedback}

In a circular accelerator, the longitudinal beam spectrum is concentrated around the revolution frequency harmonics. To reduce the beam induced voltage in a cavity with feedback, it is sufficient to reduce its impedance only in very narrow frequency bands around the components of the beam spectrum. The~1-turn delay~\cite{boussard1983,blas1991,pedersen1992,garoby1996,baudrenghien2000b,corredoura1994} and multi-harmonic~\cite{boussard1988,hirosawa2017,bertin2019a} feedback systems make use of this property by decreasing the RF system impedance in narrow frequency ranges close to multiples of the revolution frequency. Applying the general stability criterion for feedback (Eq.~\ref{eqn:maximumGainWithDirectRFFeedback}) with a narrow $\Delta \omega_{-3\,\mathrm{dB}}$ at each revolution frequency harmonic, this bandwidth reduction allows maximum gains, $G_\mathrm{max}$, well beyond the~stability limit of the direct RF feedback. 

\subsection{Longitudinal beam spectrum}

\begin{figure}[htb]
	\centering
    \includegraphics[width=.8\linewidth]{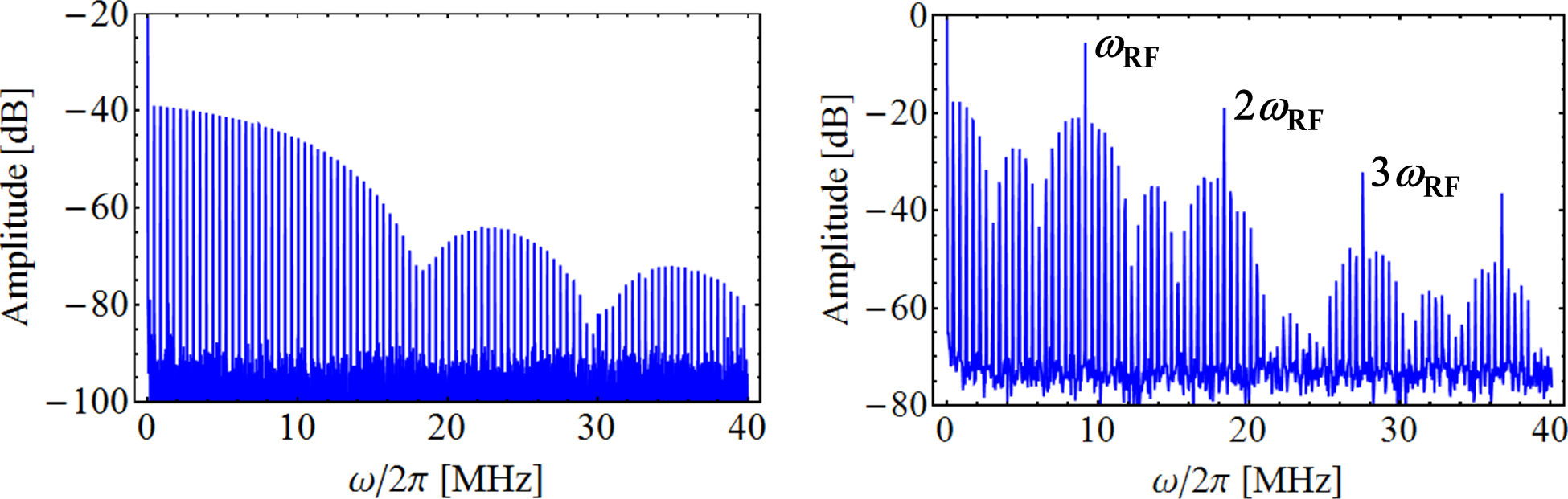}
	\caption{Measured beam spectrum for a single bunch (left) and for a train of 18 bunches in harmonic number, $h=21$ (right). Due to the periodicity only components close to multiples of the revolution frequencies are present, with a~roll-off due to the bunch length. Their amplitude is modulated according to the filling pattern.} 
	\label{fig:LongitudinalBunchBeamSpectrum}
\end{figure}

Due to the periodicity of a beam in the circular accelerator, the longitudinal beam spectrum only consists of spectral components close the harmonics of the revolution frequency. A typical beam spectrum is illustrated in Fig.~\ref{fig:LongitudinalBunchBeamSpectrum} for a single bunch~(left) as well as for a filling pattern with a sequence of 18 consecutive bunches followed by a gap of three empty bunch positions (harmonic number, $h=21$)~(right).
For the single bunch spectral components at all revolution frequency harmonics are present, and the envelope of their amplitudes is defined by the bunch shape. For the multi-bunch beam the spectrum is convoluted with the spectrum of the bunch pattern, which lowers the amplitude of many spectral lines other than the multiples of the RF frequency. The revolution frequency harmonics are the only components in the~longitudinal spectrum of a stable beam.

\begin{figure}[htb]
	\centering
    \includegraphics[width=.7\linewidth]{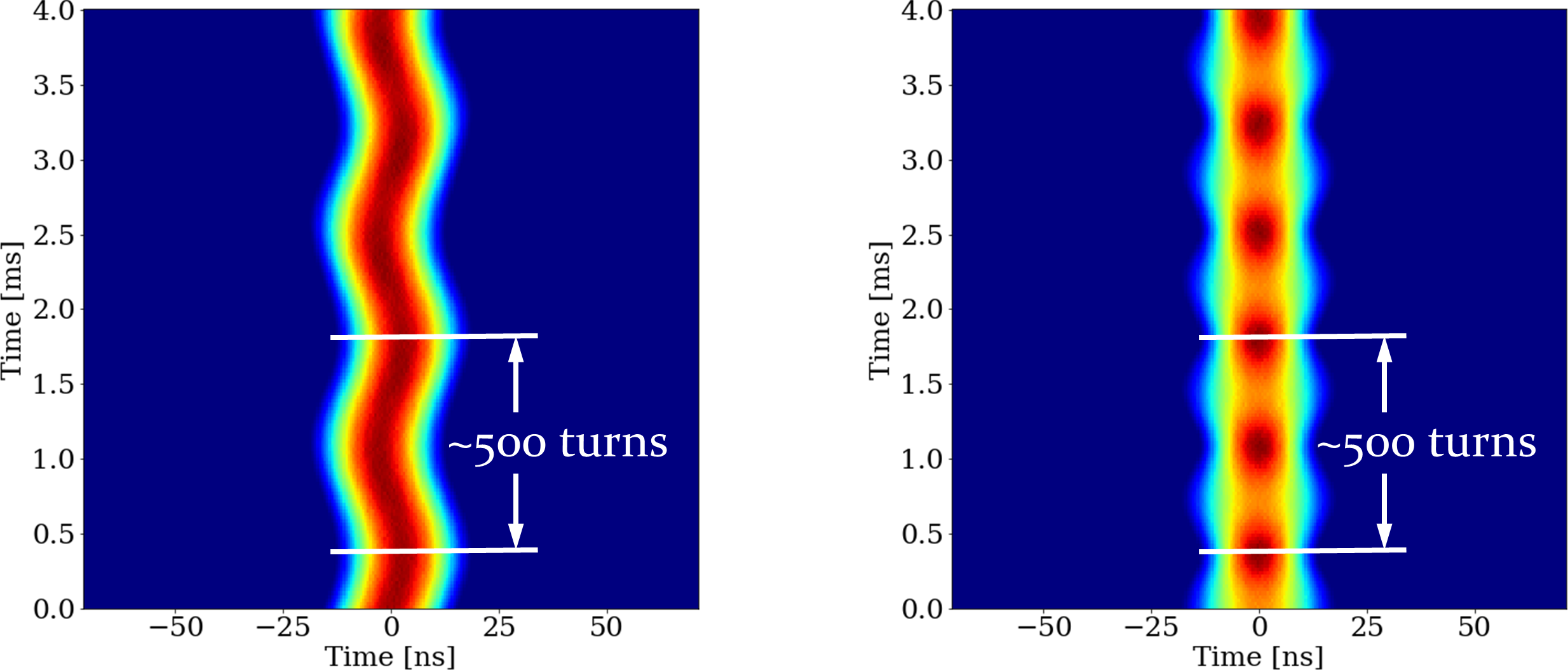}
	\caption{Simulated bunch phase (dipole, $m=1$, left) and length (quadrupole, $m=2$, right) oscillations of a single bunch. The parameters have been chosen such that the inverse synchrotron tune, $1/Q_\mathrm{S} = \omega_\mathrm{rev} / \omega_\mathrm{S} $, is about 500. At the centre of the bucket the quadrupolar synchrotron frequency is twice the dipolar one.} 
	\label{fig:LongitudinalBunchBeamSpectrumFineStructure}
\end{figure}

Additional lines in the spectrum are added for a longitudinally unstable beam. It can perform dipole, quadrupole or higher order mode bunch shape oscillations. The dipole mode, $m = 1$, corresponds to a phase oscillation at the synchrotron frequency (Fig.~\ref{fig:LongitudinalBunchBeamSpectrumFineStructure}, left). It manifests as synchrotron frequency sidebands at $\pm \omega_\mathrm{S}$ with respect to the revolution frequency harmonic.
For quadrupole modes ($m=2$), where the bunch length oscillates at twice the synchrotron frequency (Fig.~\ref{fig:LongitudinalBunchBeamSpectrumFineStructure}, right), additional sidebands at $\pm 2\omega_\mathrm{S}$ appear in the beam spectrum. The spectrum of the longitudinally unstable beam hence contains components at
\begin{equation}
    \omega = n \omega_\mathrm{rev} \pm m \omega_\mathrm{S} \hspace{1em} \text{with} \hspace{1em} n, m = 0, \pm 1, \pm 2, \ldots \, .
    \label{eqn:beamSpectrumLongitudinalComponents}
\end{equation}
At all other frequencies, the beam cannot induce any voltage into the RF system. It is worth noting that in most proton and electron synchrotrons the synchrotron frequency, $\omega_\mathrm{S}$, is much smaller than the~revolution frequency, $\omega_\mathrm{rev}$, and the synchrotron frequency sidebands are very close to the multiples of the revolution frequency.

\subsection{Periodic filters}

Relative to the RF frequency and potentially within the bandwidth of an RF cavity, the components of the longitudinal beam spectrum Eq.~(\ref{eqn:beamSpectrumLongitudinalComponents}) appear at 
\begin{equation}
    \omega = \omega_\mathrm{RF} \pm n \omega_\mathrm{rev} \pm m \omega_\mathrm{S} \hspace{1em} \text{with} \hspace{1em} n, m = 0, \pm 1, \pm 2, \ldots \, .
    \label{eqn:relevantFrequencies1TurnMultiHarmonicfeedback}
\end{equation}
Filtering only narrow bands around the revolution frequency harmonics allows extracting the entire beam spectrum, while circumventing the conventional gain limit Eq.~(\ref{eqn:maximumGainWithDirectRFFeedback}) of direct wideband feedback.

\begin{figure}[htb]
	\centering
    \includegraphics[width=.6\linewidth]{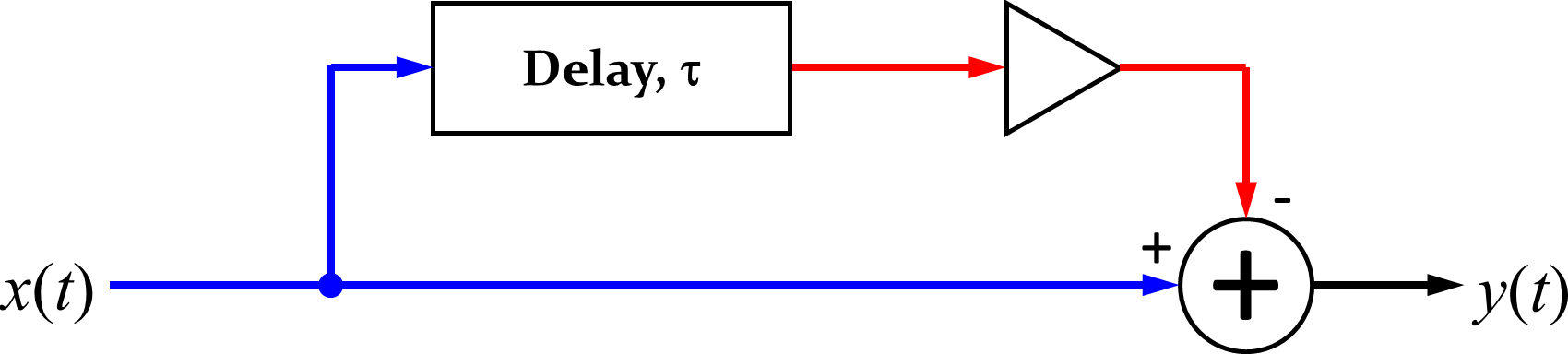}
	\caption{Simplified block diagram of a periodic notch filter. The triangle represents an optional gain or attenuation block to change the amplitude of the delayed signal.} 
	\label{fig:PeriodicNotchFilter}
\end{figure}

\begin{figure}[htb]
	\centering
    \includegraphics[width=.7\linewidth]{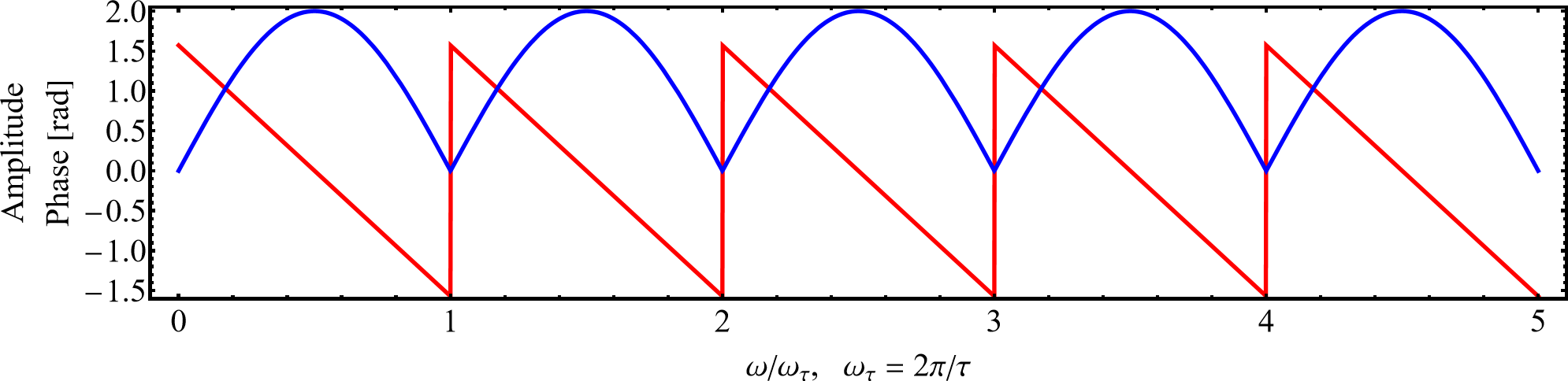}
	\caption{Transfer function in amplitude (blue) and phase (red) of the periodic notch filter according to Fig.~\ref{fig:PeriodicNotchFilter}.} 
	\label{fig:PeriodicNotchFilterTransferFunction}
\end{figure}

The diagram of the most simple periodic filter~\cite{urkowitz1957} is sketched in Fig.~\ref{fig:PeriodicNotchFilter},
where the input signal is combined with a delayed copy of itself:
\begin{equation*}
    y(t) = x(t) - x(t-\tau) \, .
\end{equation*}
Depending on the frequency, $\omega$, and delay, $\tau$, both signals may interfere constructively or destructively.
For a sinusoidal input signal, $x(t) = x(\omega) = e^{i \omega t}$, the transfer function, $H(\omega)$ of the filter can be derived from
\begin{equation*}
    y(\omega) = (1 - e^{-i \omega \tau}) e^{i \omega t} = (1 - e^{-i \omega \tau}) x(\omega) = H(\omega) x(\omega)\, .
\end{equation*}
The transfer function in amplitude (blue) and phase (red) of this periodic notch filter is plotted in Fig.~\ref{fig:PeriodicNotchFilterTransferFunction}.
To suppress revolution frequency harmonics of the beam in circular accelerators, the delay, $\tau$, is set to the revolution period of the beam. More flexibility of the filter parameters is obtained when introducing a variable gain of the buffer amplifier in Fig.~\ref{fig:PeriodicNotchFilter}.

\begin{figure}[htb]
	\centering
    \includegraphics[width=.6\linewidth]{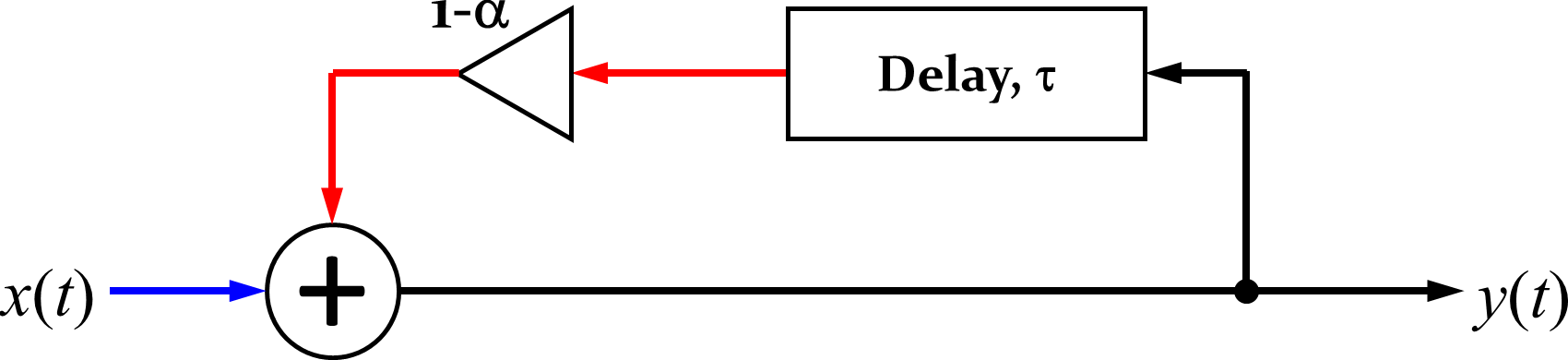}
	\caption{Simplified block diagram of a periodic band-pass filter. The triangle represents a gain or attenuation block to change the amplitude of the delayed signal.}
	\label{fig:CombFilter}
\end{figure}

\begin{figure}[htb]
	\centering
    \includegraphics[width=.7\linewidth]{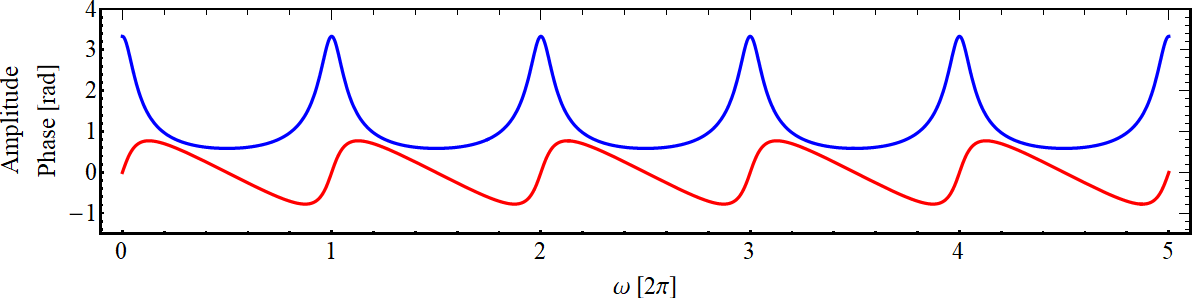}
	\caption{Transfer function in amplitude (blue) and phase (red) of the periodic band-pass filter according to Fig.~\ref{fig:CombFilter}.} 
	\label{fig:CombFilterTransferFunction}
\end{figure}

The opposite filter characteristics are achieved when feeding a delayed copy of the output signal back to input of the system (Fig.~\ref{fig:CombFilter}).
In time domain the filter transfer function can be calculated starting from
\begin{equation*}
    y(t) = x(t) + (1-\alpha) y(t-\tau) \, .
\end{equation*}
with $\alpha = 0\ldots1$ as a gain parameter and again $\tau$ as delay of the feedback path. With the ansatz of $x(t) = x(\omega) = e^{i \omega t}$ and $y(t) = y(\omega) = a(\omega) e^{i \omega t}$ the transfer function of the filter is derived as 
\begin{equation}
    y(\omega) = \frac{1}{1 - (1-\alpha) e^{-i \omega \tau}} e^{i \omega t} = \frac{1}{1 - (1-\alpha) e^{-i \omega \tau}} x(\omega) = H(\omega) x(\omega) \, .
    \label{eqn:CombFilterTransferFunction}
\end{equation}
The amplitude and phase of this transfer function are illustrated in Fig.~\ref{fig:CombFilterTransferFunction}.
Due to the constructive interference at integer multiples of the frequency $\omega = 2\pi/\tau$, with $\tau$ corresponding to the delay, this comb filter has periodic pass-bands. When the delay equals the revolution period, these pass-bands appear at all integer multiples of the revolution frequency. Their bandwidth and gain is adjusted by the filter parameter, $\alpha$. For comb filters with a very narrow bandwidth, small values of the gain parameter $\alpha$ are required. Outside the pass-bands the phase changes linearly with frequency, indicating a constant filter delay. The phase advance between adjacent pass-bands is $2\pi$. The comb filter is commonly applied to extract narrow frequency ranges around the revolution frequency harmonics, hence extracting the entire longitudinal beam spectrum while attenuating all other signals.

Comb filters are conveniently implemented in digital signal processing, with a first-in-first-out (FIFO) memory as a lossless delay line. With this technique even dynamically changeable delays have been developed for low- and medium-energy hadron synchrotron in which the revolution frequency sweeps when the particles get faster during the acceleration cycle~\cite{perrelet2013}. 

\subsection{1-turn delay feedback}

\begin{figure}[htb]
	\centering
    \includegraphics[width=.6\linewidth]{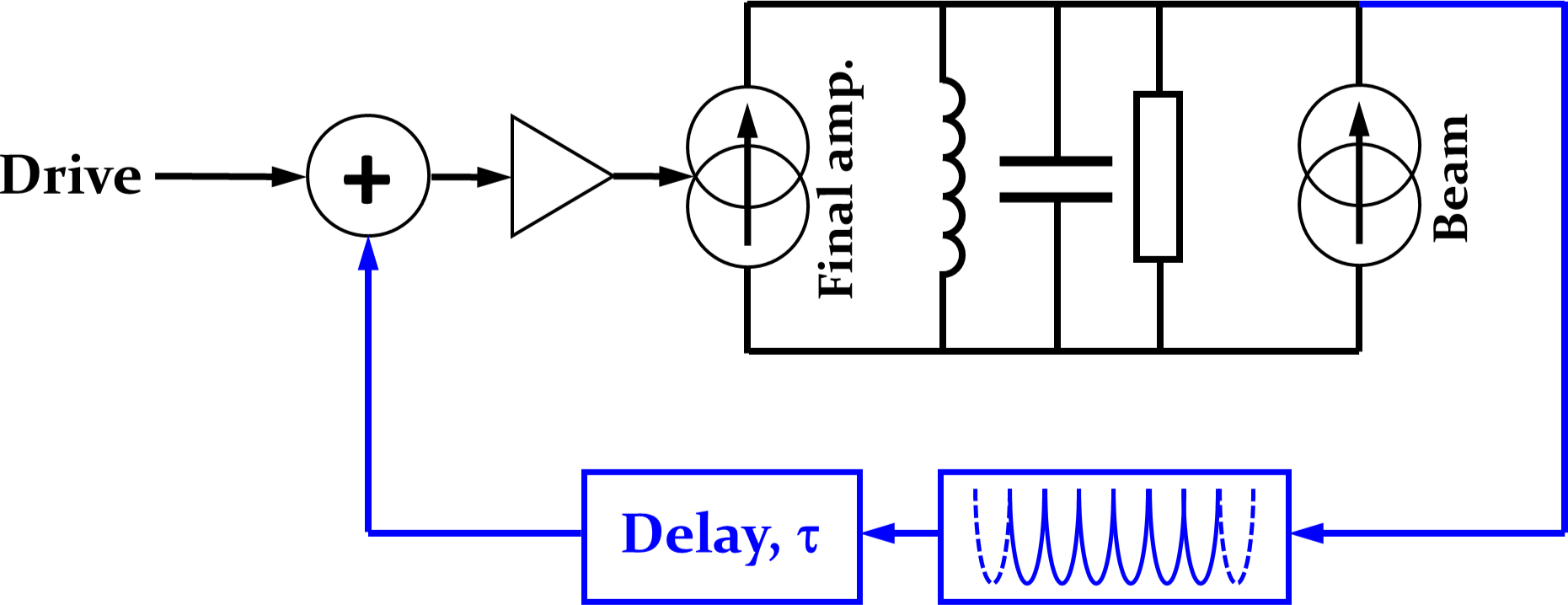}
	\caption{Simplified block diagram of a cavity driven by amplifier and beam with a 1-turn delay feedback consisting of a periodic band-pass filter followed by a delay.} 
	\label{fig:1turnDelayFeedbackSetup}
\end{figure}

The 1-turn delay feedback consists of two main building blocks~(Fig.~\ref{fig:1turnDelayFeedbackSetup}).
The comb filter extracts all signal components at and close to revolution frequency harmonics around the RF frequency, Eq.~(\ref{eqn:relevantFrequencies1TurnMultiHarmonicfeedback}), from the gap signal of the cavity. To then apply the correction at the right time, an additional delay is introduced in the feedback path to complete the total loop delay to one turn.

The cavity impedance with the feedback can be derived by extending Eq.~(\ref{eqn:differentialBeamImpedanceWithDirectRFFeedback}). The gain $G$, representing a constant for the direct RF feedback is replaced by $GH(\omega)$, the transfer function Eq.~(\ref{eqn:CombFilterTransferFunction}) of the~comb filter. The resulting transfer function hence becomes
\begin{equation*}
    Z_\mathrm{1tfb}(\omega) = \frac{ Z(\omega) }{ 1 + Z(\omega) \, G H(\omega) e^{-i \Delta \omega \tau} } \, .
\end{equation*}

\begin{figure}[htb]
	\centering
    \includegraphics[width=.4\linewidth]{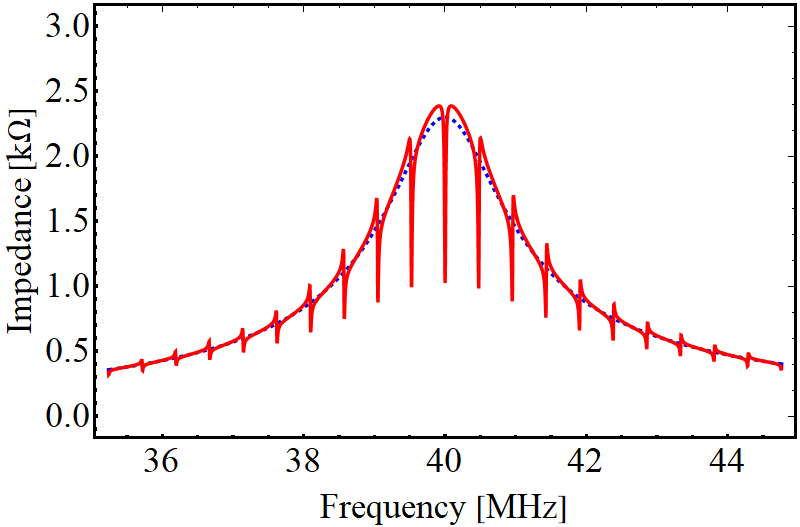}
    \hspace{2em}
    \includegraphics[width=.4\linewidth]{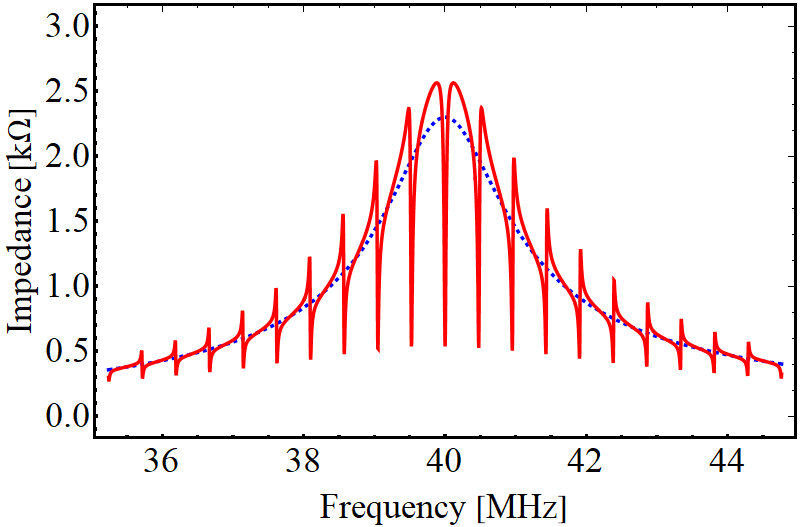}
	\caption{Calculated impedance of an RF cavity versus frequency with 1-turn delay feedback (red) compared to the~impedance of the bare cavity (blue, dotted) for moderate ($7.1\unsty{dB}$, left) and higher gain ($12.7\unsty{dB}$, right). The~central resonance of the cavity has been set to $40\unsty{MHz}$ in this example.} 
	\label{fig:1turnDelayFeedbackTransferFunction}
\end{figure}

Figure~\ref{fig:1turnDelayFeedbackTransferFunction} (left) shows the calculated impedance of an RF cavity with 1-turn delay feedback of moderate gain of about $6\unsty{dB}$.
It is characterized by narrow notches at the revolution frequency harmonics. These notches get deeper with increasing gain (Fig.~\ref{fig:1turnDelayFeedbackTransferFunction}, right). Due to the residual gain at the wrong phase of the comb filter between these frequencies, the cavity impedance is actually increased by the 1-turn delay feedback. However, as long as electrical stability of the system is maintained, this is no issue since the beam does not induce voltage at these frequencies.

\begin{figure}[htb]
	\centering
    \includegraphics[width=.4\linewidth]{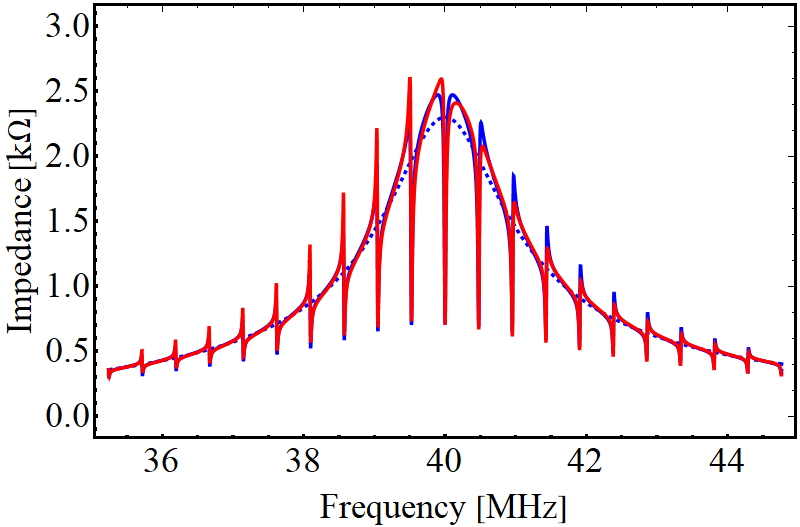}
    \hspace{2em}
    \includegraphics[width=.4\linewidth]{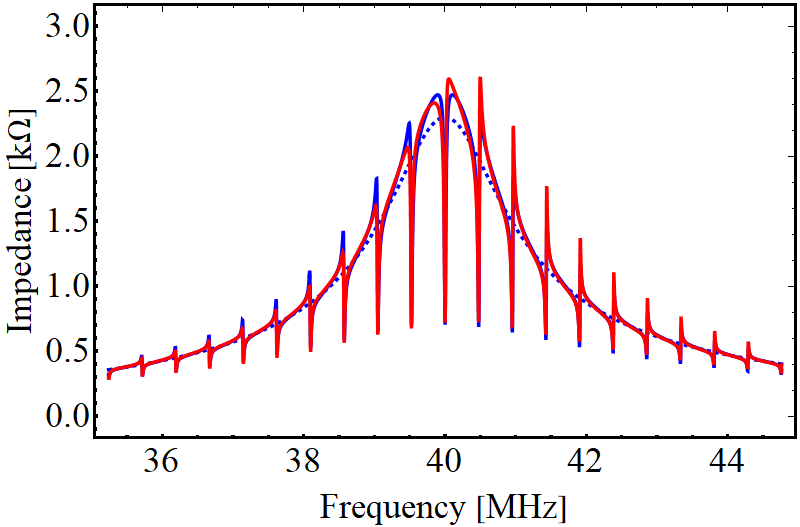}
	\caption{Calculated impedance of an RF cavity versus frequency with 1-turn delay feedback (red) compared to the impedance of the bare cavity (blue, dotted) for delay error of about minus (left) and plus (right) $300\unsty{ns}$. The~optimum delay for a symmetric transfer function is $2.1\unsty{\mu s}$ (blue, solid).} 
	\label{fig:1turnDelayFeedbackTransferFunctionWithDelayError}
\end{figure}

The gain of the 1-turn delay feedback is mainly limited by two constraints. Firstly, Eq.~(\ref{eqn:maximumGainWithDirectRFFeedback}) also applies in a modified way to the 1-turn delay feedback. The bandwidth of the cavity is to be replaced by the width of the comb filter pass-bands. Secondly, the phase of the bare cavity impedance is nonlinear, changing by $\pi/2$ within the cavity's $-3\unsty{dB}$ bandwidth. Even a perfectly adjusted negative feedback at the central RF frequency therefore has a phase error up to $\pi/4$, reducing the phase margin for electrical stability. This manifests as asymmetric notches in the impedance curve which further exaggerate the impedance increase close to the revolution frequency harmonic, ultimately driving the feedback unstable. The effect of larger errors in the delay required to complete one revolution period is illustrated in Fig.~\ref{fig:1turnDelayFeedbackTransferFunctionWithDelayError}.

\begin{figure}[htb]
	\centering
    \includegraphics[width=.8\linewidth]{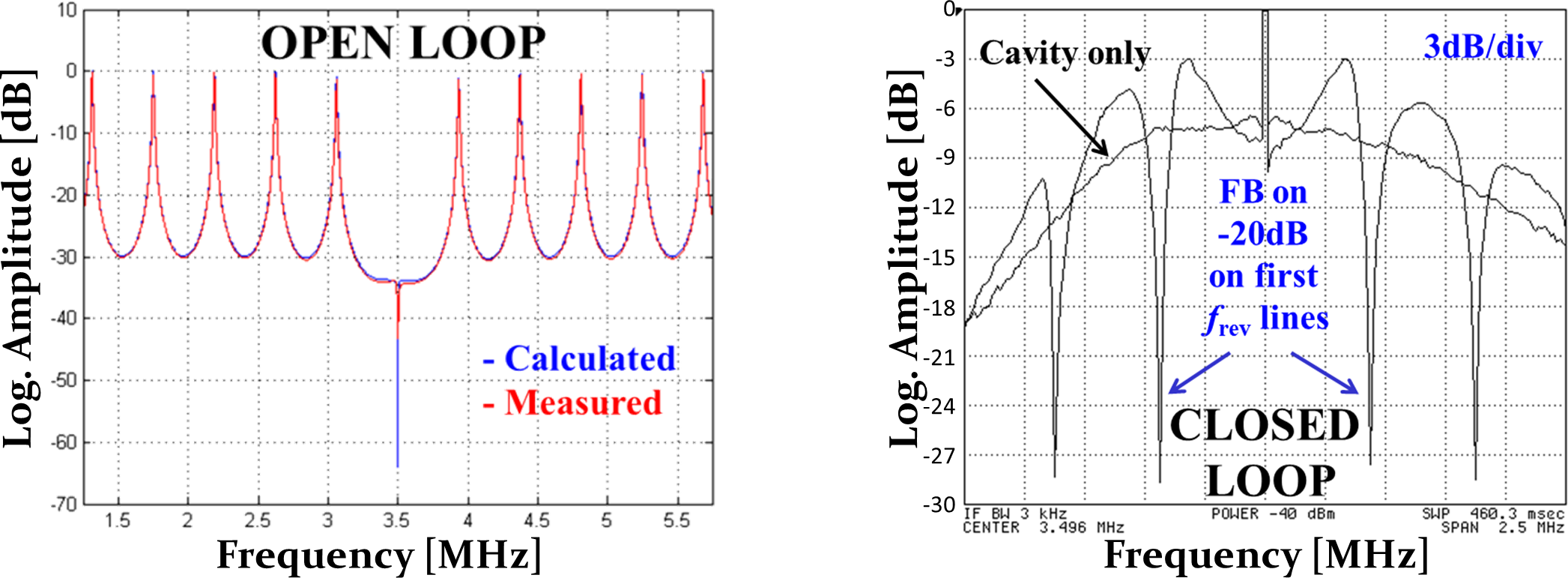}
	\caption{Open- (left) and closed-loop (right) transfer function measurement of the 1-turn delay feedback developed for the PS main accelerating cavities. Courtesy of D.~Perrelet.} 
	\label{fig:OpenLoopClosedLoop1TurnDelayFeedbackPS10MHz}
\end{figure}

As an example, Fig.~\ref{fig:OpenLoopClosedLoop1TurnDelayFeedbackPS10MHz} depicts the measured open-loop (left) and closed-loop (right) transfer function of the PS main accelerating cavity with 1-turn delay feedback.
The gain at the RF frequency is intentionally removed to not compensate the action of the voltage control loop, which regulates the~average gap voltage to the programmed value. The asymmetry of the notches at an offset of $\pm 2 f_\mathrm{rev}$ from the central resonance is clearly visible. Without further phase compensation filter, this asymmetry limits the gain of the 1-turn delay feedback.

\subsection{Multi-harmonic feedback}

As discussed earlier, the stability margin of the 1-turn delay feedback is limited by the phase advance of the cavity transfer function. The limitation is removed by using a bank of filters with an appropriate individual gain adjustment at each revolution frequency harmonic. A system with a filter bank is referred to as multi-harmonic feedback. Thanks to the individual phase correction at each revolution frequency harmonic, an additional physical delay is not required to complete one turn (Fig.~\ref{fig:1turnDelayFeedbackSetup}). This reduces the~differential phase change with frequency and improves the feedback performance.

Moreover, the phase of the individual signal processing chains can dynamically change during an acceleration cycle, which is particularly useful in hadron synchrotrons at low and medium energy operated with RF cavities at a fixed resonance frequency. In this case, revolution frequency harmonics of the beam spectrum sweep through the cavity resonance and the phases of the multi-harmonic feedback can be adjusted dynamically to compensate the frequency dependent phase of the untuned cavity.

\begin{figure}[htb]
	\centering
    \includegraphics[width=.9\linewidth]{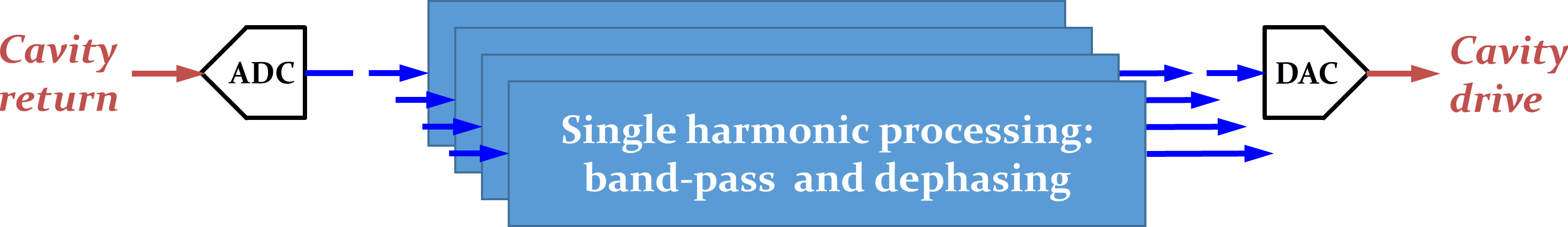}
	\caption{Simplified set-up of a fully digital multi-harmonic feedback. The signal processing consists of a bank of parallel band-pass filters, followed by a variable dephasing to compensate the phase advance of the total path at the frequency of the band-pass.} 
	\label{fig:MultiharmonicFeedbackSetup}
\end{figure}

The implementation of an analogue multi-harmonic feedback is possible~\cite{boussard1988}, but it requires significant hardware effort to cover a larger number of revolution frequency harmonics. Modern field programmable gate array (FGPA) technology provides the necessary resources to efficiently implement multi-harmonic feedback systems for several tens of signal processing channels. Figure~\ref{fig:MultiharmonicFeedbackSetup} illustrates the~overall set-up of a digital multi-harmonic feedback.
The signal processing of each channel consists of a~narrow band-pass filter, usually achieved by numerical down-conversion from RF to base band, a~low-pass filter, and up-conversion back to the RF frequency. In that configuration the phase control can be comfortably implemented by changing the phase of the numerical oscillator for down- or up-conversion.

\begin{figure}[htb]
	\centering
    \includegraphics[width=.5\linewidth]{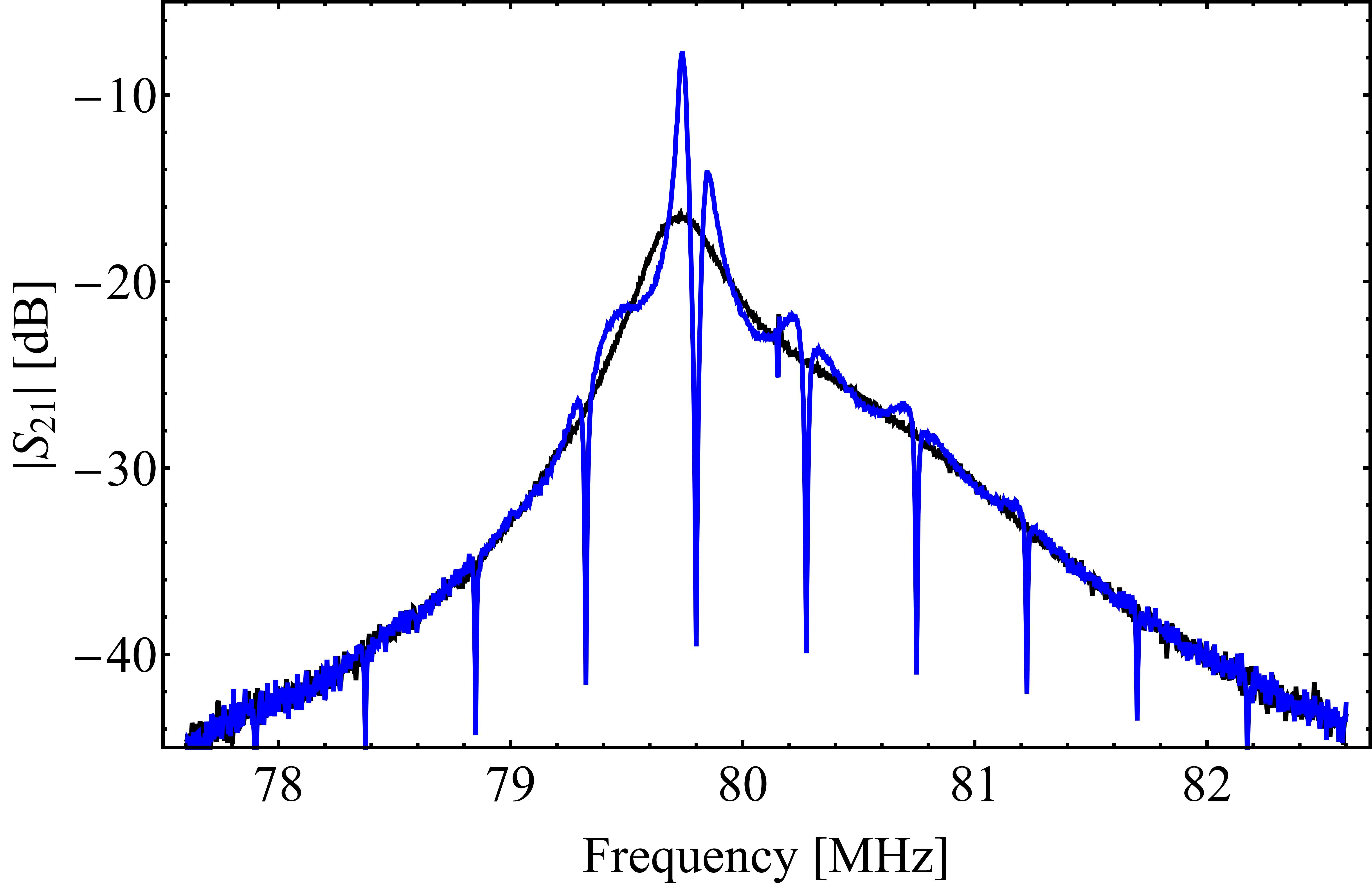}
	\caption{Measured transfer function of an $80\unsty{MHz}$ cavity in the PS with multi-harmonic feedback. As the cavity operates at a fixed frequency, the notches sweep through the resonance when the revolution frequency increases during acceleration~\cite{bertin2019a}.} 
	\label{fig:OpenClosedLoopTransferFunction80MHz}
\end{figure}

The open and closed loop transfer function of the multi-harmonic feedback for the $80\unsty{MHz}$ cavities in the PS is plotted in Fig.~\ref{fig:OpenClosedLoopTransferFunction80MHz}.
Compared to the transfer function with the 1-turn delay feedback~(Fig.~\ref{fig:1turnDelayFeedbackTransferFunction}), even the notches far away from the central resonance are perfectly symmetric, thanks to the individual phase corrections. The asymmetry of the central notch in the example is mainly caused by the large gain and the interference of neighboring signal processing channels.

\section{Global feedback}

\begin{figure}[htb]
	\centering
    \includegraphics[width=.5\linewidth]{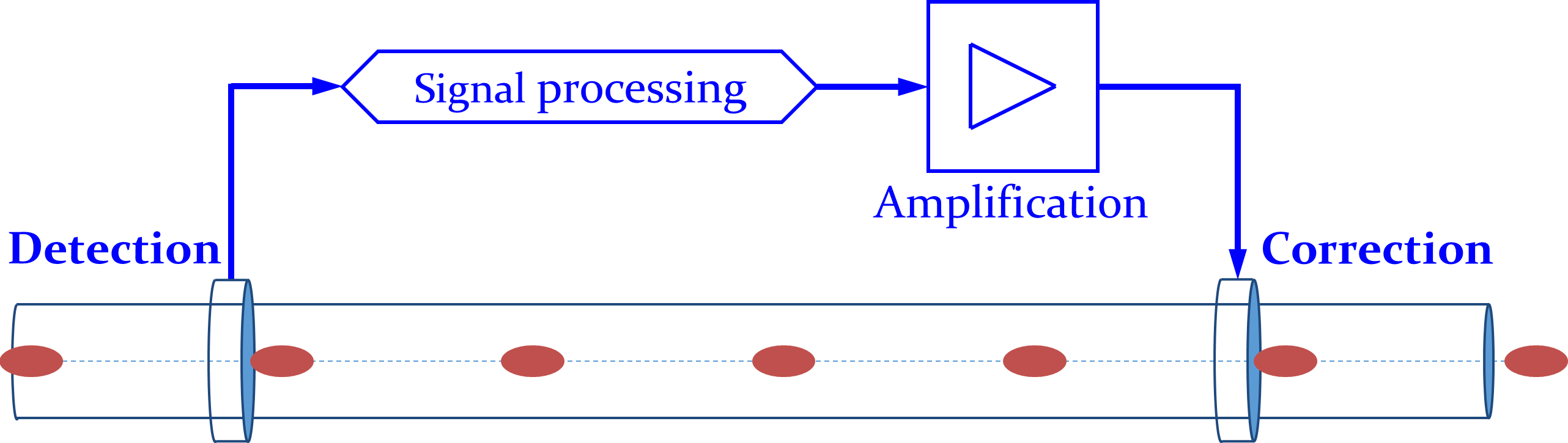}
	\caption{Basic setup of a global feedback system. A beam signal is passed through a signal processing unit, amplified and then applied to the beam.} 
	\label{fig:GlobalFeedbackOverview}
\end{figure}

When beam instabilities are driven by RF cavities, direct and 1-turn delay feedback systems are employed to cure these instabilities.  In cases where the driving source of beam instabilities is unknown, global feedback is applied~\cite{fox1993}. The generic set-up for such a global feedback system is sketched in Fig.~\ref{fig:GlobalFeedbackOverview}.
A pick-up measures a beam parameter relevant to cure an instability. This
signal is then treated by a~signal processing unit and amplified. A kicker applies the correction signal to the beam. The period of the~synchrotron frequency is the natural scale of time for the longitudinal beam motion. In most proton synchrotrons it is much larger than the revolution period. For longitudinal feedback systems the latency constraints are therefore relaxed and processing delays of several turns can be accepted. In case of signal processing in the time domain, the correction signal must be applied synchronously with the~beam, plus an integer number of revolution frequency periods. For signal processing in the frequency domain, the~notion of delay is replaced by the appropriate phasing of the correction signal in the relevant frequency ranges.

\subsection{Bunch-by-bunch feedback}

\begin{figure}[htb]
	\centering
    \includegraphics[width=.6\linewidth]{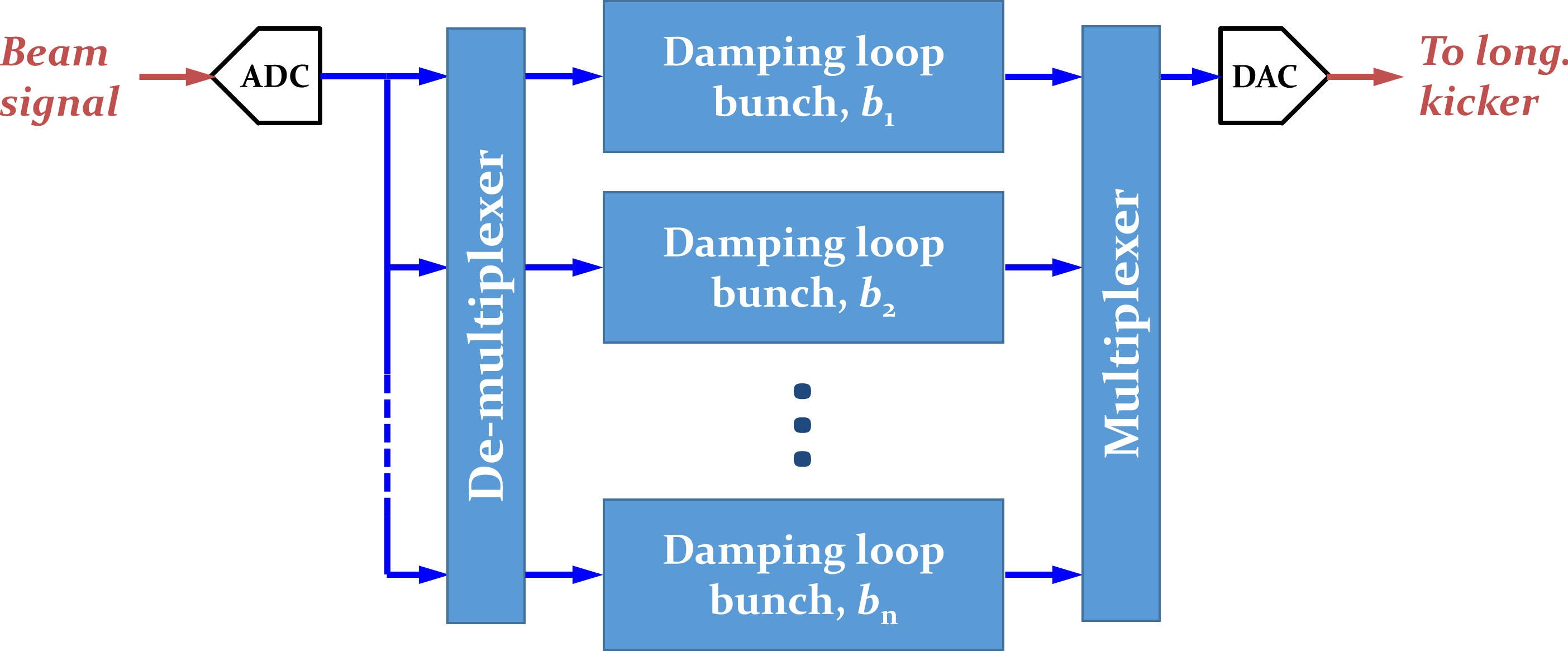}
	\caption{Overview diagram of a bunch-by-bunch feedback system working in the time domain.} 
	\label{fig:GlobalFeedbackTimeDomain}
\end{figure}

Most obvious is the functionality of bunch-by-bunch feedback systems~\cite{teytelman2016} in the time domain (Fig.~\ref{fig:GlobalFeedbackTimeDomain}).
The beam signal is de-multiplexed in time to separate the contribution of each individual bunch. In the~longitudinal plane, the bunch phase (dipole) or length (quadrupole) error is then processed by separated feedback loops per bunch. The bunch-by-bunch correction signals are finally re-multiplexed, and the combined signal is applied back to a longitudinal kicker. Detection and correction must be well synchronized with respect to the circulating beam, featuring a delay compensating the flight time between pick-up and kicker, plus an integer multiple of the revolution period. This can be guaranteed most easily for accelerators with a constant revolution frequency, and hence time-domain bunch-by-bunch feedback is most common in electron synchrotrons and storage rings.

\begin{figure}[htb]
	\centering
    \includegraphics[width=.5\linewidth]{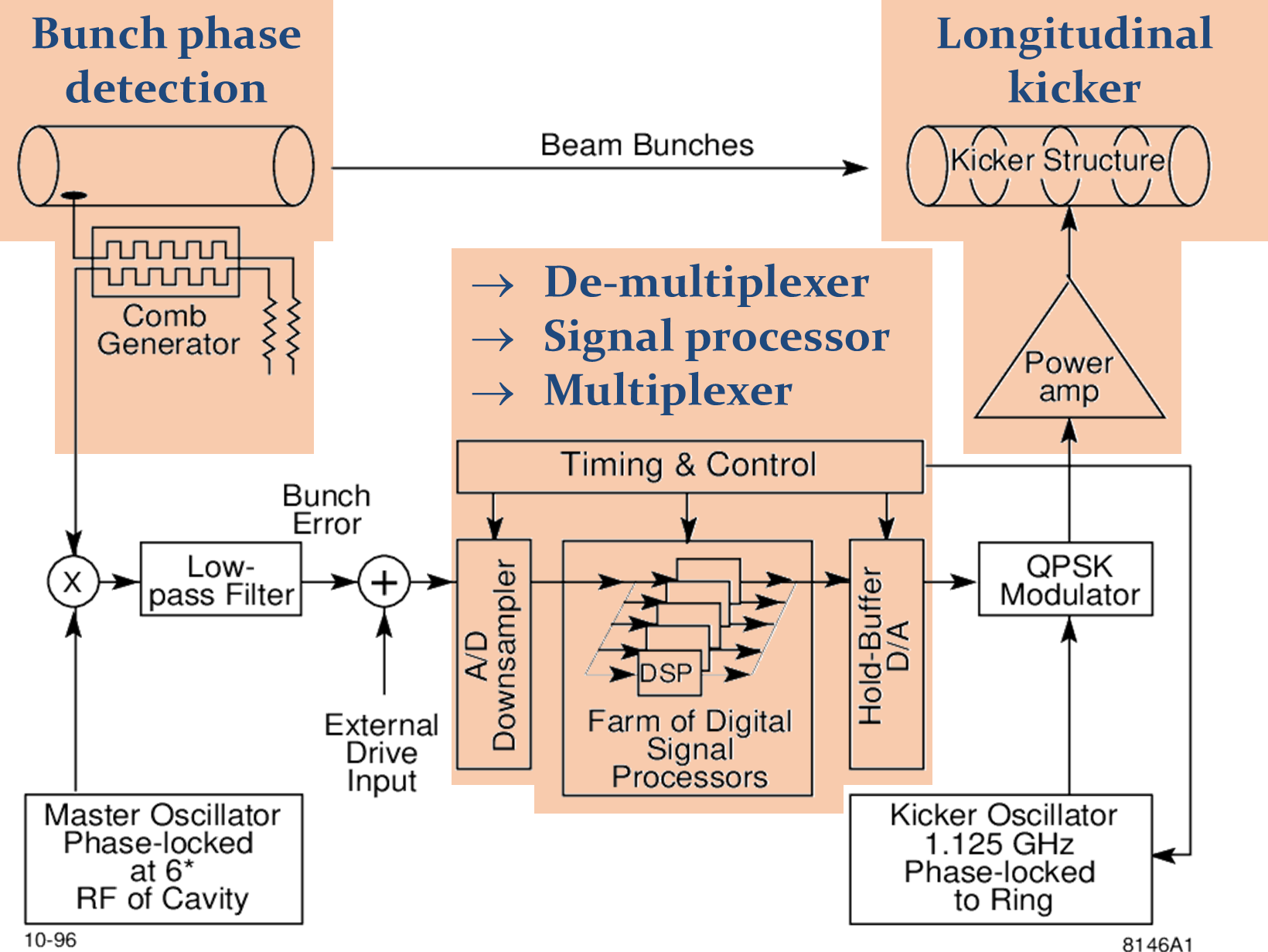}
	\caption{Block diagram of the longitudinal feedback system operated in various lepton colliders and synchrotron light sources~\cite{teytelman1999,fox1999}.}
	\label{fig:GlobalFeedbackTimeDomainExample}
\end{figure}

Figure~\ref{fig:GlobalFeedbackTimeDomainExample} illustrates the implementation of a typical example of a longitudinal feedback installation against longitudinal coupled-bunch oscillations
for high current electron storage rings~\cite{teytelman1999,fox1999}. 
With the main RF system operating at $f_\mathrm{RF} = 500\unsty{MHz}$ the phase error of each bunch is measured individually by generating a burst with a ringing filter (comb generator) at $3\unsty{GHz}$. Comparing the burst from the bunch with a multiple of the master oscillator driving the RF system, results in the real time bunch-by-bunch phase information. The digitized bunch phase error information is distributed to a farm of digital signal processors. Thanks to the short bunches due to synchrotron radiation in electron storage rings, there is no need to apply the correction in the base-band from zero to $f_\mathrm{RF}/2 = 250\unsty{MHz}$. A higher frequency band, around $1.125\unsty{GHz}$ is chosen to decrease the relative bandwidth, $\Delta f/f$, of the wideband kicker cavity.

\begin{figure}[htb]
	\centering
    \includegraphics[width=.4\linewidth]{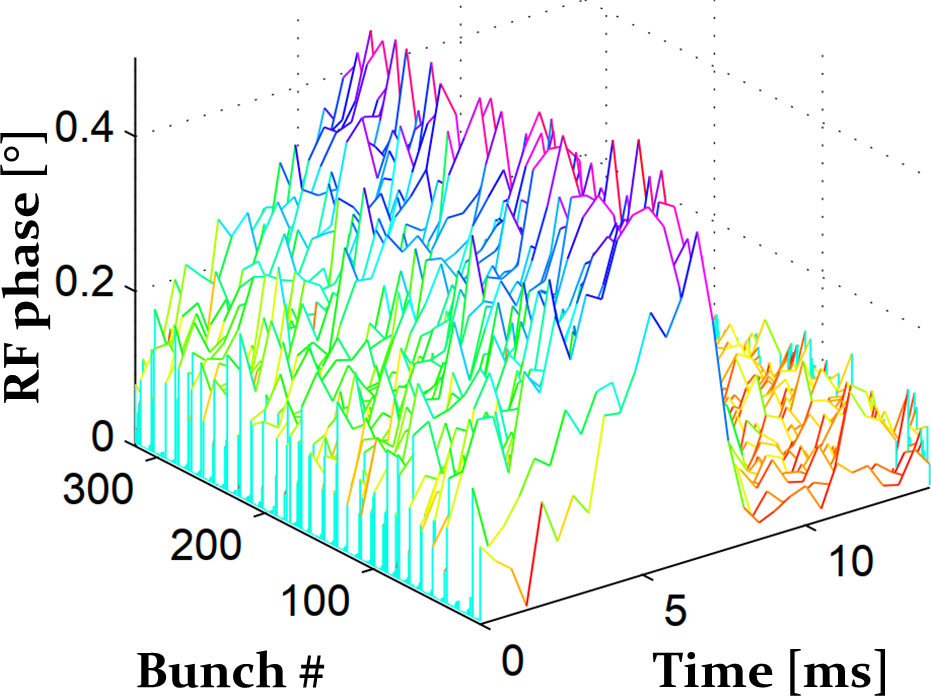}
    \hspace{2em}
    \includegraphics[width=.4\linewidth]{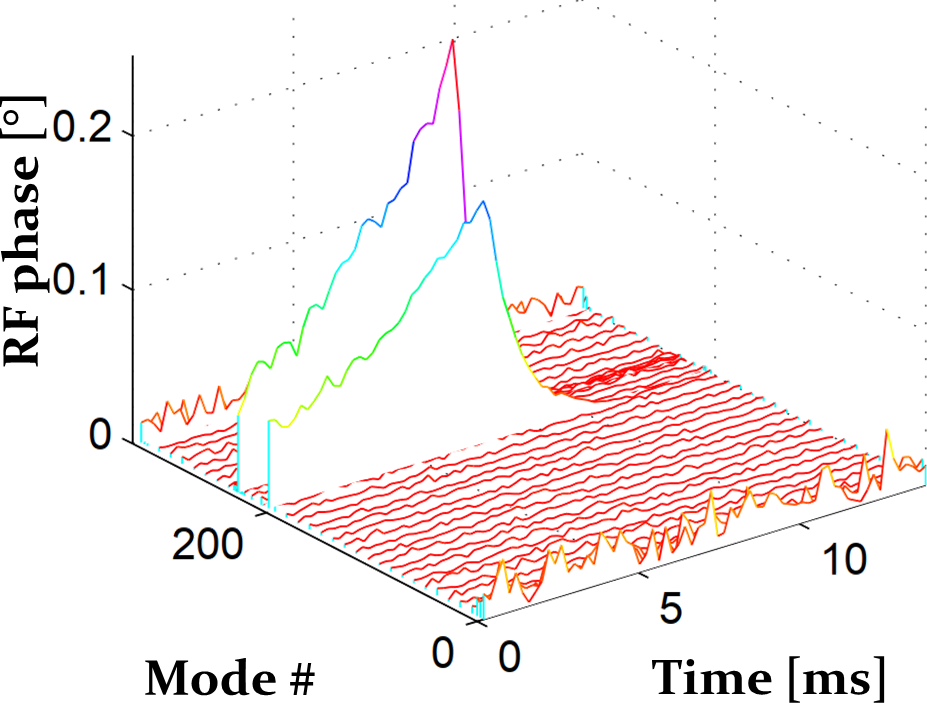}
	\caption{Time evolution of the bunch oscillation amplitudes, bunch-by-bunch (left) and mode-by-mode (right). All bunches become unstable when the feedback is disabled at $t=0$ (left). This
instability is mainly seen in two modes (right). At $t=7~\unsty{ms}$, the feedback is
again enabled and the beam is stabilised as shown in both plots~\cite{teytelman1999}.} 
	\label{fig:GlobalFeedbackTimeDomainTimeDomainFrequencyDomainMeasurements}
\end{figure}

Beyond the functionality as a longitudinal coupled-bunch oscillation damper, the setup~(Fig.~\ref{fig:GlobalFeedbackTimeDomainExample}) also allows monitoring the time evolution of the bunch phase oscillation amplitude~(Fig.~\ref{fig:GlobalFeedbackTimeDomainTimeDomainFrequencyDomainMeasurements}).
With the~feedback disabled, all bunches start to oscillate within few milliseconds~(left). When the loop is closed at a time of about $7\unsty{ms}$, these are rapidly damped.

The measured oscillations amplitudes of the bunches can also be translated by a Fourier transform into the mode domain, with each mode number, $n$, defined by a bunch-to-bunch phase advance of
\begin{equation}
    \Delta \phi = n \cdot \frac{2 \pi}{h} \, ,
\end{equation}
where $h$ is the harmonic number for the principal RF system. While all bunches oscillate in the time domain with a complicated pattern~(Fig.~\ref{fig:GlobalFeedbackTimeDomainTimeDomainFrequencyDomainMeasurements}, left), the coupled-bunch oscillation is a superposition of only two dominant modes in the mode domain~(right). In case the main modes of an instability are known, a feedback system in the frequency domain can alternatively be envisaged.

\subsection{Mode-by-mode feedback}

Damping beam instabilities in the frequency domain~\cite{pedersen1977,kriegbaum1977,bertin2019b} has two important advantages. Firstly, the correction needs only to be applied at one or few frequencies, which facilitates the design of the~feedback. Secondly, in the hadron accelerators with changing beam velocity during acceleration, they conveniently ease the synchronization between pick-up and kicker as delay is compensated by phase.

\begin{figure}[htb]
	\centering
    \includegraphics[width=.6\linewidth]{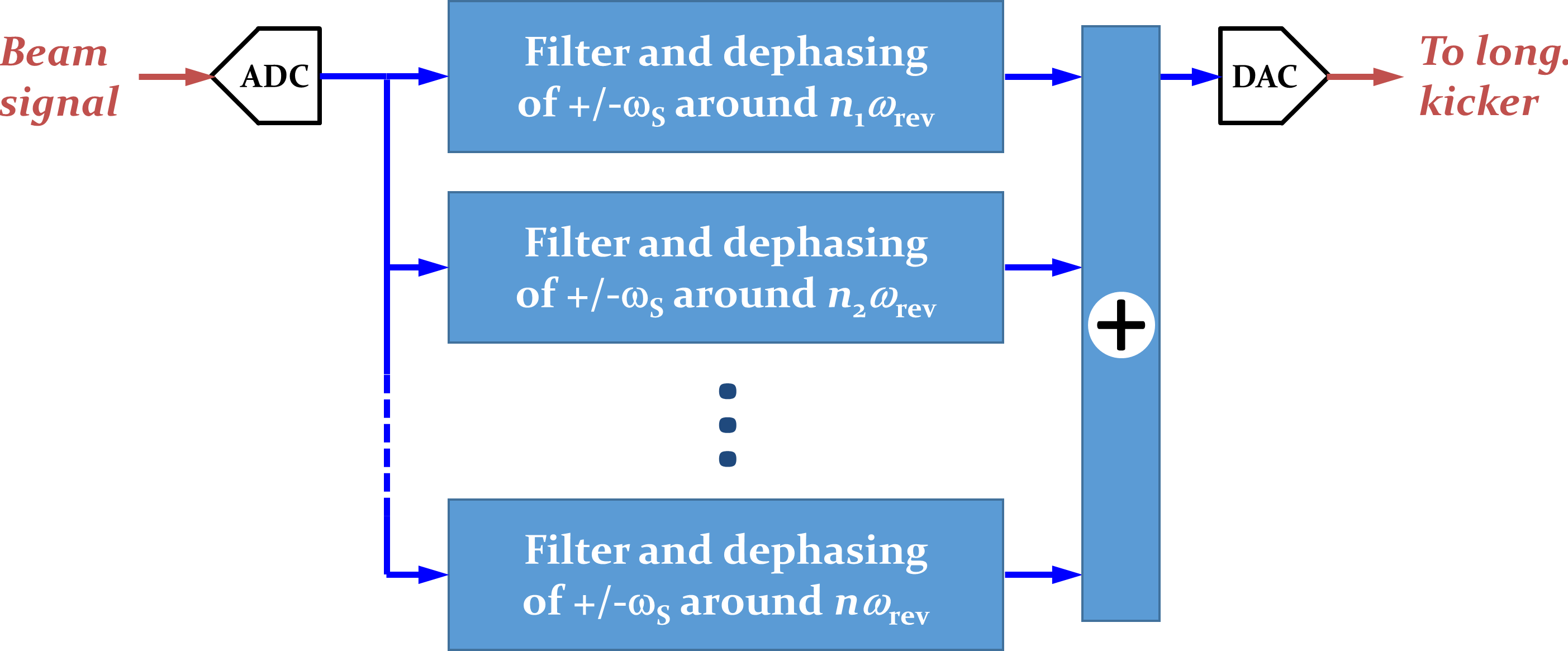}
	\caption{Overview diagram of a mode-by-mode feedback system working in the frequency domain.} 
	\label{fig:GlobalFeedbackFrequencyDomain}
\end{figure}

Figure~\ref{fig:GlobalFeedbackFrequencyDomain} sketches a typical set-up for a frequency domain feedback. 
The beam signal is digitized and treated with dedicated signal processing at each harmonic of the revolution frequency.

%An example for dipole coupled-bunch oscillations is depicted in Fig.~\ref{fig:GlobalFeedbackFrequencyDomainBunchOscillations}, measured in the configuration of a full ring of 21~bunches in harmonic, $h=21$.
%\begin{figure}[htb]
%	\centering
%    \includegraphics[width=.5\linewidth]{images/%GlobalFeedbackFrequencyDomainBunchOscillations}
%	\caption{...} 
%	\label{fig:GlobalFeedbackFrequencyDomainBunchOscillations}
%\end{figure}
%With a phase advance of $10\cdot 2 \pi/21$, the dominant mode if $=10$.

\begin{figure}[htb]
	\centering
    \includegraphics[height=.45\linewidth]{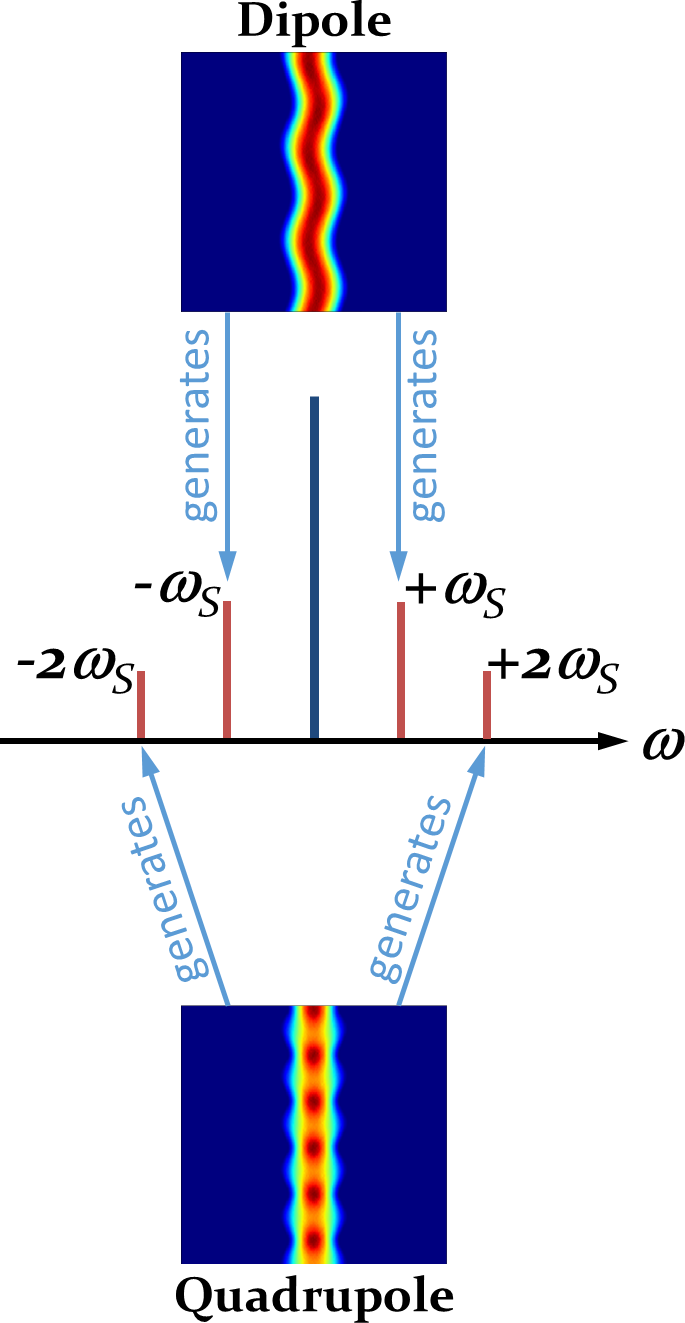}
    \hspace{7em}
    \includegraphics[height=.45\linewidth]{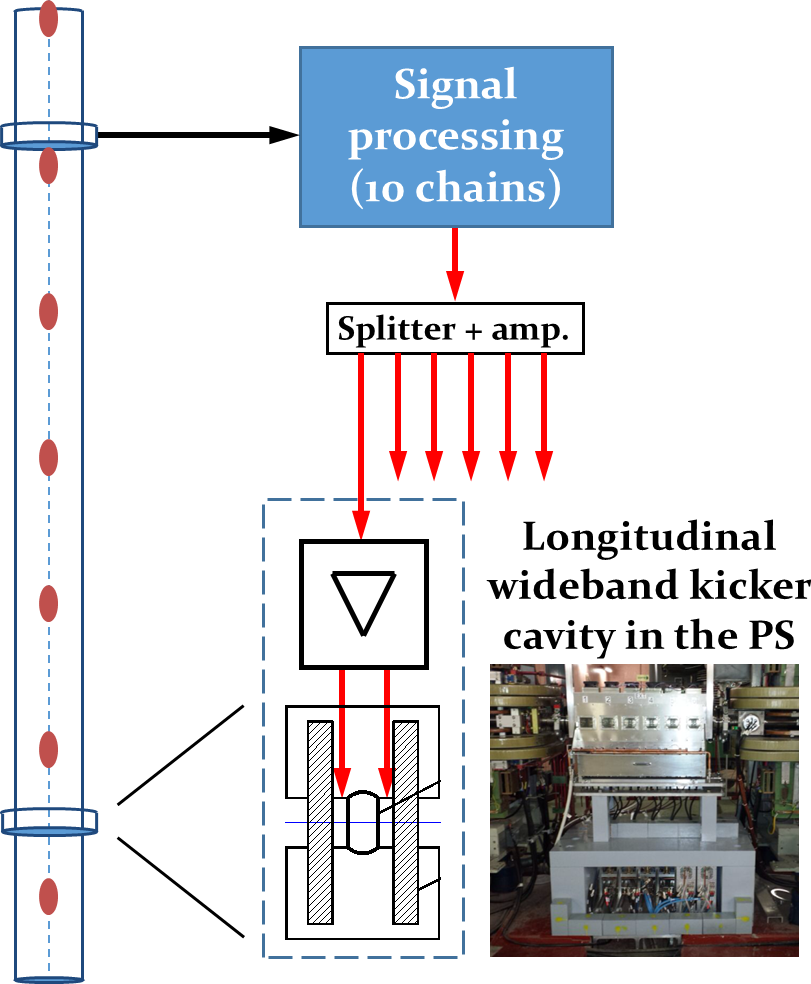}
	\caption{Longitudinal beam spectrum close to a revolution frequency harmonic (left). Dipole oscillations in time domain (top insert) generate synchrotron frequency sidebands, due to the phase modulation of the bunch arrival time. Quadrupole oscillations (bottom insert) cause an amplitude modulation at twice the synchrotron frequency, which causes the second pair of sidebands. A frequency- or mode-domain feedback, as realized for LHC-type beams in the CERN PS (right), detects the synchrotron frequency side-bands and suppresses them to mitigate longitudinal coupled-bunch oscillations. The insert shows a photo of the wideband cavity installed in the PS ring, consisting of six cells with magnetic alloy material to achieve a bandwidth from $0.45\unsty{MHz}$ to $5\unsty{MHz}$.} 
	\label{fig:GlobalFeedbackFrequencyDomainBunchOscillationSpectrumFeedbackTimeDomainExamplePS}
\end{figure}

In the frequency domain longitudinal coupled-bunch oscillations manifest themselves in the beam spectrum as synchrotron frequency side-bands at the revolution frequency harmonics~\cite{pedersen1977} according to Eq.~(\ref{eqn:beamSpectrumLongitudinalComponents}). Figure~\ref{fig:GlobalFeedbackFrequencyDomainBunchOscillationSpectrumFeedbackTimeDomainExamplePS} (left) illustrates the beam spectrum close to one revolution frequency harmonic.
In the presence of dipole coupled-bunch oscillations ($m=1$), side-bands below and above the revolution frequency harmonic at $n \omega_\mathrm{rev}$ appear, spaced by the synchrotron frequency. For bunch length oscillations, these sidebands are located at minus and plus twice the synchrotron frequency. Suppressing these lines in the beam spectrum by a frequency-domain feedback efficiently stabilizes the beam. 

To mitigate coupled-bunch oscillations with LHC-type beams in the PS, a frequency-domain feedback system has been developed with full mode coverage at a principal RF harmonic of $h=21$. While the common mode ($n=0$) is controlled by the beam phase loop via the phase of the main accelerating systems, all other coupled-bunch modes ($n=1\ldots20$) are handled by the coupled-bunch feedback. Thanks to the symmetry of the beam spectrum~\cite{pedersen1977}, in total ten signal processing channels are sufficient, each covering two modes simultaneously~(Fig.~\ref{fig:GlobalFeedbackFrequencyDomainBunchOscillationSpectrumFeedbackTimeDomainExamplePS}, right). The main challenge is the longitudinal kicker. It has to cover the frequency range from $f_\mathrm{rev} = \omega_\mathrm{rev}/(2\pi)$ ($0.45\unsty{MHz}$) to $f_\mathrm{RF}/2$ ($5\unsty{MHz}$) and to deliver a gap voltage of few kilovolts~\cite{paoluzzi2013}. This coupled-bunch feedback system allowed to almost double the~intensity of the LHC-type beam~\cite{bertin2019b}.

\section{Conclusion}

Longitudinal feedback is essential in high intensity accelerators. Direct, 1-turn delay as well as multi-harmonic feedback keep the beam induced voltage under control and ensure the stability of the RF system. Impedance reductions by more than three orders of magnitude with combined loops have been achieved. When the impedance of the RF system drives the beam instability, they are an efficient means to remove an instability at the source.

In case a beam instability is observed without the knowledge of its source, global feedback can be applied. The signature of the instability is detected in the time or frequency domain, processed and fed back to the beam. Such systems have become vital installations in many high-current
accelerators. Without feedback the beam would become unstable and would thus
be unusable.

\section{Acknowledgement}

The author would like to thank Wolfgang H\"ofle, Andreas Jankowiak, Erk Jensen, Danilo Quartullo, Markus Ries, Elena Shaposhnikova and Frank Tecker for discussions and material provided in preparation of this course. Thomas Bohl is acknowledged for his valuable corrections of the manuscript and numerous suggestions for improvements.


\begin{thebibliography}{99}


    \bibitem{boussard1991} D.~Boussard, \emph{Design of a Ring RF System}, CERN SL/91-2 (RFS, rev.), CERN, Geneva, Switzerland, 1991, \url{https://cds.cern.ch/record/1023436}.

    \bibitem{boussard1985} D.~Boussard, \emph{Control of cavities with high beam loading}, Part. Acc. Conf. 1985, Vancouver, Canada, 1985, pp.~1852--1856, \url{https://proceedings.jacow.org/p85/PDF/PAC1985_1852.PDF}.
    
    \bibitem{pedersen1985} F.~Pedersen, \emph{A novel RF cavity tuning feedback scheme for heavy beam loading}, Part. Acc. Conf. 1985, Vancouver, Canada, 1985, pp.~2138--2140, \newline \url{https://proceedings.jacow.org/p85/PDF/PAC1985_2138.PDF}.

    \bibitem{rees1989} G.~H.~Rees, \emph{RF system design for control of heavy beam loading in circular machines}, 3$^\mathrm{rd}$ Workshop on the INFN Eloisatron Project: New Techniques for Future Accelerators II --- RF and Microwave Systems, Erice, Italy, 1987, pp. 245--266, \newline \url{https://link.springer.com/chapter/10.1007/978-1-4613-0751-8_12}. 

    \bibitem{garoby1989} R.~Garoby, J.~Jamsek, P.~Konrad, G.~Lobeau, G.~Nassibian, \emph{RF System for High Beam Intensity Acceleration in the CERN PS}, Part. Acc. Conf. 1989 (PAC89), Chicago, Illinois, USA, 1989, pp.~135--137, \url{https://proceedings.jacow.org/p89/PDF/PAC1989_0135.PDF}.

    \bibitem{pedersen1992} F.~Pedersen, \emph{RF Cavity Feedback}, B factories : The State-of-the-Art in Accelerators, Stanford, California, USA, 1992, pp.~192--207, \url{https://cds.cern.ch/record/244817}. 

    \bibitem{garoby1996} R.~Garoby, \emph{Low level RF and feedback}, Joint US-CERN-Japan Acc. School on RF Engineering for Part. Acc., Tsukuba, Japan, 1996, pp.~455--489, \url{https://cds.cern.ch/record/328252}.

    \bibitem{baudrenghien2000a} P.~Baudrenghien, \emph{Low level RF systems for synchrotrons : part II: High Intensity. Compensation of the beam induced effects}, CERN-2005-003, CERN, Geneva, Switzerland, 2005, pp.~175--209, \url{https://cds.cern.ch/record/702662/}.

    \bibitem{dey2001} J.~Dey, J.~Reid, J.M.~Steimel, \emph{Narrowband Beam Loading Compensation in the Fermilab Main Injector Accelerating Cavities}, Part. Acc. Conf. 2001 (PAC2001), Chicago, Illinois, 2001, pp.~876--877, \url{https://proceedings.jacow.org/p01/PAPERS/MPPH047.PDF}.

    \bibitem{coupard2014} J.~Coupard, H.~Damerau, A.~Funken, R.~Garoby, S.~Gilardoni, B.~Goddard, K.~Hanke, A.~Lombardi, D.~Manglunki, M.~Meddahi, B.~Mikulec, G.~Rumolo, E.~Shaposhnikova, M.~Vretenar (eds.), \emph{LHC Injectors Upgrade, Technical Design Report}, CERN-ACC-2014-0337, CERN, Geneva, Switzerland, 2014, \url{https://cds.cern.ch/record/1976692}.

    \bibitem{benedikt2000} M.~Barnes, M.~Benedikt (ed.), E.~Blackmore, A.~Blas, J.~Borburgh, R.~Cappi, M.~Chanel, V.~Chohan, F.~Cifarelli, G.~Clark, G.~Daems, A.~Fowler, R.~Garoby, J.~Gonzalez, D.~Grier, J.~Gruber, S.~Hancock, C.~E.~Hill, A.~Jansson, E.~Jensen, S.~Koscielniak, A.~Krusche, P.~Maesen, F.~Mammarella, K.~D.~Metzmacher, A.~Mitra, R.~Losito, J.~Olsfors, M.~Paoluzzi, J.~Pedersen, R.~Poirier, U.~Raich, K.~Reiniger, T.!Ries, J.~P.~Riunaud, J.~P.~Royer, M.~Sassowsky, K.~Schindl, H.~Sch\"onauer, L.~Sermeus, M.~Thivent, H.~Ullrich, W.~Van~Cauter, F.~V\"olker, M.~Vretenar, \emph{The PS complex as proton pre-injector for the LHC : design and implementation report}, CERN 2000-03, CERN, Geneva, Switzerland, 2000, pp.~42--48, \url{https://cds.cern.ch/record/449242}.

    \bibitem{boussard1983} D.~Boussard, G.~Lambert, \emph{Reduction of the apparent impedance of wide band accelerating cavities by RF feedback}, Part. Acc. Conf. 1983 (PAC83), Santa Fe, New Mexico, USA, 1983, pp.~2239--2241, \url{https://proceedings.jacow.org/p83/PDF/PAC1983_2239.PDF}.

    \bibitem{baudrenghien2000b} P.~Baudrenghien, G.~Lambert, \emph{Reducing the impedance of the travelling wave cavities: feed-forward and one turn delay feed-back}, 10th Workshop on LEP-SPS Performance (Chamonix X), Chamonix, France, 2000, pp.~94--101, \url{https://cds.cern.ch/record/485863}.

    \bibitem{blas1991} F.~Blas, R.~Garoby, \emph{Design and Operational Results of a ``One-turn-delay Feedback'' for Beam Loading Compensation of the CERN PS Ferrite Cavities}, Part. Acc. Conf. 1991 (PAC91), San Francisco, California, USA, 1991, pp.~1398--1400, \newline \url{https://proceedings.jacow.org/p91/PDF/PAC1991_1398.PDF}.

    \bibitem{corredoura1994} P.~Corredoura, L.~Sapozhnikov, R.~Tighe, \emph{RF Feedback Development for the PEP-II B Factory}, European Part. Acc. Conf. 1994 (EPAC94), London, England, 1994, pp.~1954-1956, \newline \url{https://proceedings.jacow.org/e94/PDF/EPAC1994_1954.PDF}.

    \bibitem{boussard1988} D.~Boussard, \emph{RF feedback applied to a multicell superconducting cavity},  European Part. Acc. Conf. 1988 (EPAC88), Rome, Italy, 1988, pp.~985--987, \newline \url{https://proceedings.jacow.org/e88/PDF/EPAC1988_0985.PDF}.

    \bibitem{hirosawa2017} K.~Hirosawa, K.~Akai, E.~Ezura, T.~Kobayashi, K.~Nakanishi, M.~Nishiwaki, S.~I.~Yoshimoto, \emph{Development of a Longitudinal Feedback System for Coupled Bunch Instabilities Caused by the Accelerating Mode at SuperKEKB}, Intl. Part. Acc. Conf. 2017 (IPAC2017), Copenhagen, Denmark, 2017, pp.~3989--3991, \url{https://proceedings.jacow.org/ipac2017/papers/thpab115.pdf}.

    \bibitem{bertin2019a} F.~Bertin, Y.~Brischetto, H.~Damerau, A.~Jibar, D.~Perrelet, \emph{Impedance reduction of the high-frequency cavities in the CERN PS by multi-harmonic feedback}, Low Level RF Workshop 2019 (LLRF2019), Chicago, Illinois, USA, 2019, \url{https://arxiv.org/abs/1910.06874}.

    \bibitem{urkowitz1957} H.~Urkowitz, \emph{Analysis and Synthesis of Delay Line Periodic Filters}, IRE Transactions on Circuit Theory, Vol. 4, No. 2, pp.~41--53, 1957, \url{https://doi.org/10.1109/TCT.1957.1086353}.

    \bibitem{perrelet2013} D.~Perrelet, \emph{New CERN PS 10 MHz Cavity One-turn Feedback Hardware and Beam Tests }, Low Level RF Workshop 2013 (LLRF2013), Lake Tahoe, California, USA, 2013, \newline \url{https://conferences.lbl.gov/event/27/contributions/1768/}.

    \bibitem{fox1993} J.~D.~Fox, N.~Eisen, H.~Hindi, I.~Linscott, G.~Oxoby, L.~Sapozhnikov, M.~Serio, \emph{Feedback Control of Coupled-Bunch Instabilities}, Part. Acc. Conf. 1993 (PAC93), Washington, D.C., USA, 1993, pp.~2076-2080, \url{https://proceedings.jacow.org/p93/PDF/PAC1993_2076.PDF}.

    \bibitem{teytelman2016} D.~Teytelman, \emph{Coupled-Bunch Instabilities in Storage Rings and Feedback Systems}, Synchrotron Light Sources and Free-Electron Lasers, Springer, Cham, 2016, pp.~605--628, \newline \url{https://doi.org/10.1007/978-3-319-14394-1_20}.

    \bibitem{fox1999} J.~Fox, R.~Larsen, S.~Prabhakar, D.~Teytelman, A.~Young, A.~Drago, M.~Serio, W.~Barry, G.~Stover, \emph{Multibunch instability diagnostics via digital feedback systems at PEP-II, DA$\Phi$NE, ALS and SPEAR}, Part. Acc. Conf. 1999 (PAC99), New York, New York, USA, 1999, pp.~636--640, \newline \url{https://proceedings.jacow.org/p99/PAPERS/FRBR4.PDF}.

    \bibitem{teytelman1999} D.~Teytelman \textit{et al.}, \emph{Architecture and technology of 500 Msample/s feedback systems for control of coupled-bunch instabilities},  Intl. Conf. on Accelerator and Large Experimental Physics Control Systems 1999 (ICALEPCS1999), Trieste, Italy, 1999, pp.~252--254, \newline \url{https://proceedings.jacow.org/ica99/papers/wc1o02.pdf}.

    \bibitem{pedersen1977} F.~Pedersen, F.~Sacherer, \emph{Theory and performance of the longitudinal active damping system for the CERN PS Booster}, Part. Acc. Conf. 1977 (PAC77), Chicago, Illinois, USA, 1977, pp.~1396--1398, \url{https://proceedings.jacow.org/p77/PDF/PAC1977_1396.PDF}.

    \bibitem{kriegbaum1977} B.~Kriegbaum, F.~Pedersen, \emph{Electronics for the longitudinal active damping system for the CERN PS Booster}, Part. Acc. Conf. 1977 (PAC77), Chicago, Illinois, USA, 1977, pp.~1695--1697, \newline \url{https://proceedings.jacow.org/p77/PDF/PAC1977_1695.PDF}.

    \bibitem{paoluzzi2013} M.~Paoluzzi, H.~Damerau, \emph{Design of the PS longitudinal damper}, CERN-ACC-NOTE-2013-0019, CERN, Geneva, Switzerland, 2013, \url{https://cds.cern.ch/record/1599194}.

    \bibitem{bertin2019b} F.~Bertin, H.~Damerau, G.~Favia, D.~Perrelet, \emph{Active methods of suppressing longitudinal multi-bunch instabilities}, ICFA mini-Workshop on Mitigation of Coherent Beam Instabilities in Part. Accel., Zermatt, Switzerland, 2019, pp.~197-202, \newline \url{https://e-publishing.cern.ch/index.php/CYRCP/article/view/1249}.



    






%	\bibitem{bib:dome1984} G. D\^{o}me, \emph{Theory of RF Acceleration and RF Noise}. In: CERN Accelerator School: Antiprotons for Colliding-beam Facilities, CERN, Geneva, Switzerland, 1984, available at the URL \url{http://cds.cern.ch/record/863008}.
	
%	\bibitem{bib:bovet1970} C. Bovet et al., \emph{A selection of formulae and data useful for the design of A.G. synchrontrons}, CERN-MPS-SI-INT-DL-70-4, CERN, Geneva, Switzerland, 1970, available at the URL \url{http://cds.cern.ch/record/104153}.

%	\bibitem{bib:pirkl1995} W. Pirkl, \emph{Longitudinal Beam Dynamics}. In: CERN Accelerator School : 5th Advanced Accelerator Physics Course, Rhodes, Greece, 1995, available at the URL \url{https://cds.cern.ch/record/302486}.

%	\bibitem{bib:montague1977} B. W. Montague, \emph{Single-Particle Dynamics - RF Acceleration}, In:  1st International School of Particle Accelerators ``Ettore Majorana'' - Theoretical aspects of the behaviour of beams in accelerators and storage rings, CERN 77-13, Erice, Italy, 1977, available at the URL \url{https://cds.cern.ch/record/118362}.
	
%	\bibitem{bib:tecker2006} F. Tecker, \emph{Longitudinal beam dynamics}. In: CERN Accelerator School: Advanced Accelerator Physics, CERN-2014-009, Trondheim, Norway, 2014, available at the URL \url{http://cds.cern.ch/record/1982417/}.

%	\bibitem{bib:tecker2019} F. Tecker, \emph{Longitudinal Beam Dynamics in Circular Accelerators}, In: CERN-Accelerator-School course on Introduction to Accelerator Physics, Vysoke-Tatry, Slovakia, 2019, available at the URL \url{https://cas.web.cern.ch/previous-schools}.
	
%	\bibitem{bib:ferrario2014} M. Ferrario, \emph{Space Charge Effects}. In: CERN Accelerator School: Advanced Accelerator Physics, CERN-2014-009, Trondheim, Norway, 2014, available at the URL \url{https://cds.cern.ch/record/1982426}.
	
%	\bibitem{bib:hancock2010} S. Hancock et al., \emph{Single-batch Filling of the CERN PS for the LHC-type Beams}, IPAC2010, Kyoto, Japan, 2010, pp. 699--701, available at the URL \url{http://accelconf.web.cern.ch/AccelConf/IPAC10/papers/mopd014.pdf}.

%	\bibitem{bib:hzb2015} Helmholtz Zentrum Berlin (HZB), \emph{Technical Design Study BESSY VSR, Variable pulse length Storange Ring}, Helmholtz-Zentrum Berlin f\"ur Materialien und Energie GmbH, Berlin, Germany, 2015, avaiable at \url{https://www.helmholtz-berlin.de/media/media/angebote/bibliothek/reports/r0001-bessy-vsr-tds.pdf}.

%	\bibitem{bib:hofmann2006} A. Hofmann, \emph{Landau damping}, In: CERN-Accelerator-School course on Introduction to Accelerator Physics, CERN-2006-002, Zeuthen, Germany, available at the URL \url{http://cds.cern.ch/record/941315}.

%	\bibitem{bib:zotter1981} B. Zotter, \emph{Longitudinal Stability of Bunched Beams, Part II: Synchrotron Frequency Spread}, CERN SPS 81/19 (DI), CERN, Geneva, Switzerland, 1981, available at URL \url{http://cds.cern.ch/record/132556}.
	
%	\bibitem{bib:zotter2012} B. Zotter, \emph{Sacherer Formulae}, In: A. W. Chao (ed.), M. Tigner (ed.), \emph{Handbook of Accelerator Physics and Engineering}, 2nd edition, World Scientiﬁc, Singapore, Singapore, 2012, pp.~150--152.

%    \bibitem{bib:bramham1977} P. Bramham et al., \emph{Active Landau Cavity on the 4th Harmonic of the RF Frequency}, CERN ISR-RF-TH-AH-cr, CERN, Geneva, Switzerland, 1977, available at URL \url{http://cds.cern.ch/record/1131181}.
    
%    \bibitem{bib:shaposhnikova1998} E. Shaposhnikova et al., \emph{Study of Different Operating Modes of the 4th RF Harmonic Landau Damping System in the CERN SPS}, EPAC1998, Stockholm, Sweden, 1998, pp. 978--980, available at URL \url{http://accelconf.web.cern.ch/e98/PAPERS/THP09A.PDF}.
    
%    \bibitem{bib:shaposhnikova2005} E. Shaposhnikova et al., \emph{Beam transfer functions and beam stabilisation in a double RF system}, PAC2005, Knoxville, Tennesee, USA, 2005, pp. 2300--2302, available at URL \url{http://accelconf.web.cern.ch/accelconf/p05/PAPERS/MPPP033.PDF}. 

\end{thebibliography}
\end{document}